\AtBeginDocument{\raggedbottom}
\documentclass[sigconf,nonacm]{acmart} \ifdefined\pdfsuppressptexinfo\pdfsuppressptexinfo=2\fi\hypersetup{pdfsource={main.tex}}\usepackage{booktabs}
\usepackage{array} \usepackage{tikz} \usetikzlibrary{arrows.meta,positioning,calc} \newcommand{\figfont}{\fontencoding{T1}\fontfamily{DejaVuSans-TLF}\fontsize{7}{8.4}\selectfont\hyphenpenalty=10000
} \newcommand{\figtt}[1]{{\fontfamily{DejaVuSansMono-TLF}\selectfont#1}} \tikzset{ fig/.style={font=\figfont,
line width=0.5pt, x=1mm, y=1mm}, figbox/.style={draw, rounded corners=0.6mm, inner sep=1.1mm, align=center},
fignote/.style={figbox, fill=black!8}, fighead/.style={font=\figfont\bfseries, inner sep=0.5mm}, figflow/.style={-{Latex[length=1.5mm]}},
figkey/.style={-{Latex[length=1.5mm]}, dashed}, figdata/.style={-{Latex[length=1.5mm]}, line width=1.1pt}}
\tikzset{ expbox/.style={figbox, inner sep=0.9mm}, exphit/.style={fill=black!22}, exptxt/.style={anchor=west,
inner sep=0pt, align=left}, expmark/.style={draw, minimum width=2.9mm, minimum height=2.9mm, inner sep=0pt},
exprule/.style={black!35}, expkey/.pic={\draw(0,0) circle (0.6); \draw(0.6,0) -- (2.5,0); \draw(1.9,0)
-- (1.9,-0.65); \draw(2.5,0) -- (2.5,-0.65);}, exptable/.pic={\draw[fill=white] (0,0) rectangle (5.4,3.9);
\draw(0,2.8) -- (5.4,2.8); \draw(1.8,0) -- (1.8,3.9); \draw(3.6,0) -- (3.6,3.9);}} \newcolumntype{L}[1]{>{\raggedright\arraybackslash}p{#1}}
\newcommand{\system}{Coffer} 
\setcopyright{none}

\title{Coffer: Per-Tenant Key Control for Retained AI Data in Shared Lakehouse Tables}

\author{Weihan Jiang} \email{wjiang@paloaltonetworks.com} \affiliation{\institution{Palo Alto Networks}\city{Santa
Clara}\state{California}\country{USA}}

\author{Ye Guo} \email{yeguo@paloaltonetworks.com} \affiliation{\institution{Palo Alto Networks}\city{Santa
Clara}\state{California}\country{USA}}

\author{Christopher M. de Vries} \email{cdevries@paloaltonetworks.com} \affiliation{\institution{Palo
Alto Networks}\city{Berlin}\country{Germany}}

\begin{document} \begin{abstract} Services built on large language models retain prompts, chats
and model outputs so customers can view and continue past sessions. Services also use these records for
quality control and, with approval, model improvement. Enterprises require the records to be secure and
private. Encrypting each tenant's data under its own key permits independent cryptographic control. Shared
lakehouse tables suit large datasets read by many jobs. Customer-managed keys in lakehouses and data services
generally cover a table or a larger unit such as a cluster. Tenants sharing a table then share its key.

We present \system{}, a lakehouse that gives each tenant independent key control in a single shared table.
Tenants share the table, but each file holds one tenant's data, encrypted under that tenant's key. The
default mode uses customer-managed encryption keys (CMEK) in the cloud's key service and supports the
most features. Customers can also use keys in their own Vault. The key dependency model is central to
\system{}. Table metadata records each file's tenant and exact key version. These records identify the
files a key-state change affects. A protocol defines how each path that touches the data, such as writes,
reads, and external SQL queries, responds when it observes the change.

\system{}'s tables are append-only during ingestion and designed for retained sensitive data. \system{}
uses Apache Beam for data processing. A pipeline written once runs on supported engines. \system{}'s engine-agnostic
canonical data layer uses open-format Parquet files. We therefore expect to support other engines. Like
other lakehouses, \system{} implements core table facilities in its own metadata format. These include
schema evolution, atomic commits of table metadata, catalogs, retention and maintenance. We evaluated
\system{} on Google Cloud. All experiments used synthetic data. \end{abstract}

 \maketitle

\section{Introduction} Many artificial intelligence services retain large volumes of customer prompts,
chats and model outputs. In the year to July 2026, nearly 500 Google Cloud customers each processed over
a trillion tokens~\cite{pichai2026q2}. We target append-only interaction records. Customers use them to
view and continue past sessions. Services use them for feature evaluation, quality control and, where
permitted, training.

These records are private and some are confidential. Some AI platforms now offer customer-managed encryption
keys (CMEK) for such data~\cite{anthropicCmek}.

A lakehouse suits large datasets read by many jobs. It stores data in open formats such as Apache Parquet\footnote{Apache,
Apache Iceberg, Apache Parquet and Apache Beam are trademarks of the Apache Software Foundation; HashiCorp
Vault is a trademark of HashiCorp. TPC, TPC Benchmark and TPC-DS are trademarks of the Transaction Processing
Performance Council. Other names are trademarks of their owners. These organizations do not endorse \system{}
or this paper.} on low-cost object storage. A metadata layer adds the management features of a data warehouse~\cite{armbrust2021lakehouse}.
Table formats such as Delta Lake and Apache Iceberg supply this layer. They track each table's files and
commit changes atomically so several engines can use the table~\cite{armbrust2020deltalake, icebergSpec}.
The native table-encryption schemes we examined use customer-managed keys at table scope or above. Apache
Iceberg's documented table-encryption scheme uses one master key per table~\cite{icebergEncryption}. Google
Bigtable, a managed wide-column store, uses one key per cluster~\cite{bigtableCmek} (\S\ref{sec:landscape}).
Tenants sharing an Iceberg table encrypted under one table key, or a CMEK-protected Bigtable cluster,
thus share that key. A table or cluster per tenant adds catalog objects and can complicate permissions
and ingestion. With a table per tenant, cross-tenant queries span many tables.

To our knowledge, \system{} is the first lakehouse that gives each tenant independent key control over
its files in a shared table, with defined responses when that key becomes unusable. Each immutable Parquet
file holds one tenant's records under that tenant's key. CMEK in Cloud KMS is the default and offers the
most features. We also support keys that stay in the customer's own Vault (hold your own key, HYOK). Evaluation
of HYOK is limited (\S\ref{sec:trust}). Apache Beam pipelines ingest and read tables on engines such as
Google Cloud Dataflow. The platform that deploys \system{} is the \emph{host}. It can enable \system{}'s
projector for external SQL queries. The projector accounts for per-tenant keys and publishes metadata
over the same files encrypted by the storage service. BigQuery queried those files through the projection
in our evaluation (\S\ref{sec:external}).

The \emph{key dependency model} (\S\ref{sec:evidence}) is central to \system{}. It makes each tenant's
key state part of the table's data lifecycle. The host binds each tenant to a key. Each file commit records
its tenant and exact key version. This metadata identifies the files of the one tenant affected by a key-state
change. When a tenant cuts off the service's access to its key, \system{} retries the batches the provider
refuses for that tenant or sends them to the host's dead-letter queue (DLQ), and drops them only if configured.
Other tenants' batches can continue. By default, \system{} refuses a read that needs files under a key
version it observes as unusable or cannot check. A caller can instead opt in to a partial result: it receives
the rows \system{} can still read, together with a coverage report that lists every needed file that was
left out, and the reason, such as an unusable key version, so an incomplete result is never presented
as complete (\S\ref{sec:coverage}). External SQL queries that meet a key refusal fail; after maintenance
observes an unusable version and refreshes the projection, it omits that version's files. The key dependency
model and the per-tenant key-control protocol over it, which fixes how each path (writes, \system{}'s
own reads, external SQL queries, and the key-state report) acts on what it observes about a tenant's key
(Section~\ref{sec:protocol}), define these responses without managing keys: tenants or the host manage
keys, and the provider enforces access (\S\ref{sec:trust}).

In the integrated cloud run, once each tested path observed the disabled key, the affected tenant's writes
went to the DLQ and reads stopped returning its rows. Other tenants' writes continued and opt-in reads
returned their rows. Re-enabling the key restored access; in a 20-tenant run, input in flight at restoration
was then committed (\S\ref{sec:cloud}). Comparing two matched \system{} deployments queried through BigQuery
(per-tenant keys versus one shared key), median elapsed-time ratios ranged from 0.87 to 1.20 across queries
(geometric mean 1.02). In our cloud deployment, across single-tenant and all-tenant queries through BigQuery,
\system{}'s median elapsed time was 0.83--1.19 times shared-key Iceberg's, and its median slot time was
0.75--1.20 times Iceberg's (\S\ref{sec:layouts}). Trino, an open-source distributed SQL query engine,
returned the expected results for the same queries on the same data. Through Trino, \system{}'s median
elapsed time was 0.94--3.16 times shared-key Iceberg's. Independent tenant cut-off requires that no key
ever serves two tenants (\S\ref{sec:properties}) and that \system{}, the host, and the cloud services
behave as specified (\S\ref{sec:trust}).

We make four contributions. \begin{itemize} \item A key dependency model and protocol that govern how
writes handle key failures, how reads report missing files, how external projections reflect key state,
and what an operator can establish about key destruction (Section~\ref{sec:protocol}). \item A shared
lakehouse table that confines each file to one tenant and exposes the same data to Beam and compatible
external query engines (Sections~\ref{sec:arch}, \ref{sec:engines}, and~\ref{sec:impl}). \item A benchmark
suite for analytical queries over shared and per-tenant table layouts, streaming ingestion, keyed reads,
and key-state changes, with protocol checks on a test machine and documented configurations (Section~\ref{sec:eval}).
\item A cloud evaluation of tenant key disablement, re-enablement, and key destruction, together with
measurements of the costs of per-tenant keys (Section~\ref{sec:eval}). \end{itemize} \section{Background
and Related Work} \label{sec:background}

\subsection{Lakehouses and table formats} \label{sec:lakehouse} A lakehouse keeps data in open, directly
accessible file formats such as Parquet on object storage and adds a metadata layer that supplies a warehouse's
management features: transactions, versioning, schema enforcement, and governance~\cite{armbrust2021lakehouse}.
Table formats such as Delta Lake, Iceberg, and Hudi provide that layer~\cite{armbrust2020deltalake, icebergSpec,
hudiSpec}. They organize analytical files into tables and pool tenants' data under a common schema: manifests,
or a transaction log, list the files with statistics that let readers skip files a query cannot match,
and each commit publishes a new snapshot of the file set atomically, in Iceberg by swapping the table's
metadata pointer. Around this core they provide the facilities that Section~\ref{sec:impl} revisits: snapshots,
schema evolution, catalogs~\cite{chandra2025unitycatalog}, planning that prunes files by partition values
and column statistics, maintenance (compacting small files, expiring snapshots, removing orphan files~\cite{icebergMaintenance,
hudiSpec}), and governance~\cite{armbrust2021lakehouse, armbrust2020deltalake}. An open table format is
also an interchange point: \system{}'s \emph{projector} publishes Iceberg metadata, a \emph{projection},
over \system{}'s own files, which BigQuery reads in place as an Iceberg external table~\cite{icebergMultiEngine,
bigqueryExternal} (\S\ref{sec:external}).

\subsection{Customer-managed keys and envelope encryption} \label{sec:landscape} Cloud object stores encrypt
objects under provider-managed keys by default. With a \emph{customer-managed encryption key} (CMEK),
the storage service encrypts an object under a key that the customer controls in the provider's key service,
and object stores accept a different key for each object \cite{gcsCmek, s3SseKms}; bring your own key
(BYOK) is CMEK with imported key material. In \emph{envelope encryption}, the writer encrypts the data
with a data key and stores that key with the data, wrapped, that is, encrypted, under a key-encryption
key in a key service \cite{gcpEnvelope}; the key service can be one the customer operates (hold your own
key, HYOK), such as a Vault Transit engine, which encrypts on request and does not store the data it encrypts
\cite{vaultTransit}. Cloud KMS key versions may be enabled, disabled, scheduled for destruction, or destroyed~\cite{gcpKmsKeyStates}.
Disabling is reversible and typically takes effect within a minute~\cite{gcpKmsConsistency}; after the
scheduled waiting period, a destroyed non-reimportable version is permanently unavailable to the customer~\cite{gcpKmsDestroyRestore}.

The native table-encryption schemes we examined attach a customer-managed key at table or broader scope.
In Iceberg's documented table-encryption scheme a table master key in the key service wraps key-encryption
keys, and encrypted manifest lists and manifests carry the keys of the files beneath them \cite{icebergEncryption}:
few key-service calls open many files, and disabling the master key reaches every tenant. BigQuery, a
data warehouse, supports a customer-managed key per table in its native storage, with dataset and project
defaults; its external tables instead use the underlying storage service's encryption \cite{bigqueryCmek}.
Amazon S3 Tables, managed storage for Iceberg tables, uses for each table the key selected at creation,
explicitly or through its table bucket's default~\cite{s3TablesKms}. Google Bigtable has a key per cluster,
not per table \cite{bigtableCmek}; Databricks Unity Catalog takes a key per catalog backed by default
storage \cite{databricksUcCmk} and Snowflake per account \cite{snowflakeTss}, and BigQuery's Cloud EKM
and Snowflake's external-key integrations keep those scopes \cite{gcpEkm, snowflakeTss}.

Deletion is hard to complete when replicas, backups, and caches hold copies~\cite{reardon2013sok}. Destroying
the key versions a tenant's files depend on makes those files, and encrypted copies the table cannot locate,
undecryptable without finding each copy~\cite{nist80088}, if no other decryption path remains; plaintext
copies such as DLQ messages, logs, and query results are not covered, and the scope is a tenant, not a
data subject.

\subsection{Apache Beam} \label{sec:beam} Apache Beam is a programming model with language SDKs for batch
and streaming pipelines~\cite{akidau2015dataflow,beamOverview}. A \emph{runner} executes a pipeline's
transforms on a distributed \emph{Beam engine} such as Google Cloud Dataflow or Apache Flink~\cite{carbone2015flink},
and an expansion service lets a Python pipeline use a Java transform~\cite{beamMultiLanguage}.

\subsection{Tenant isolation in analytical storage} \label{sec:setting} We consider a service provider
that retains records for many \emph{tenants}, its customer organizations, and analyzes them together.
The alternative to separating customers at the key scopes of \S\ref{sec:landscape} (\S\ref{sec:layouts}
measures the cost of a table per tenant, Figure~\ref{fig:analytics}) is to share tables and separate tenants
inside them. K9db encrypts each owner's microdatabase under that owner's key in a row store \cite{dakalbab2023k9db}.
Parquet encodes a column's values across many rows (dictionary, run-length, delta) and compresses the
pages \cite{parquetEncodings}; its modular encryption works on those pages with keys per file or column,
not per row \cite{parquetEncryption}. Object stores, however, accept a key per object, so tenants can
share a table whose files each belong to one tenant. Section~\ref{sec:arch} describes how \system{} builds
a usable lakehouse on that primitive.

\subsection{Related work} \label{sec:related} \textbf{Lakehouses and encryption.} Delta Lake, Iceberg,
Hudi, and cloud warehouses support shared analytics under varied key scopes~\cite{armbrust2020deltalake,icebergSpec,hudiSpec,icebergEncryption,bigqueryCmek}.
Alternatives include a table per customer, custom per-object keys~\cite{gcsCmek,s3SseKms}, or BigQuery
AEAD keys per customer's values; plaintext queries must decrypt those values~\cite{bigqueryAead}. HDFS
records each file's wrapped data key and wrapping zone-key version~\cite{hdfsEncryption}. DuckLake catalogs
file keys~\cite{ducklakeEncryption}, and Data 360 documents customer root keys~\cite{data360RootKeys};
neither documents tenant keys in one shared table. \system{} makes the key dependency part of each file's
admission and lifecycle, and specifies the behavior of its own write, read, and reporting paths.

\textbf{Privacy compliance by construction.} K9db, Edna, and Sesame enforce ownership, disguises, or policy
regions in web applications~\cite{dakalbab2023k9db,tsai2023edna,dakalbab2024sesame}, while Zeph enforces
user policies on streams cryptographically~\cite{burkhalter2021zeph}. Studies of GDPR quantify deletion
costs in data systems~\cite{shastri2020gdpr,sarkar2020lethe}. \system{} targets shared, retained analytical
tables and does not provide general-purpose policy compliance. \textbf{Cryptographic access control.}
Membrane grants analysts cryptographic access to the rows and cells of authorized SQL views~\cite{kumar2025membrane}.
\system{} addresses a complementary question: how a shared table responds when a customer can disable
or destroy the key protecting its retained files. \textbf{Erasure and audit.} Vanish and the Ephemerizer
make data inaccessible through loss of keys, and Keypad audits access through key retrieval~\cite{geambasu2009vanish,perlman2005ephemerizer,geambasu2011keypad}.
Secure-deletion research and sanitization guidance emphasize residual copies and recovery paths~\cite{reardon2013sok,nist80088}.
\system{}'s shred report (\S\ref{sec:shred}) applies bounded inventory and cloud key-version checks to
that setting.

\section{\system{} Overview} \label{sec:arch} This section presents \system{}'s architecture (\S\ref{sec:tablemodel}),
trust and custody boundaries (\S\ref{sec:trust}), and design challenges (\S\ref{sec:challenges}).

\subsection{Architecture} \label{sec:tablemodel} \textbf{Table.} The host declares each table in a specification.
One column, the \emph{isolation key}, defines the tenant: rows with the same value belong to the same
tenant. The specification also names the table's retention classes, its sensitive columns, and the filter
columns that the user assigns (\S\ref{sec:challenges}). A table is created and evolved through a catalog
(Section~\ref{sec:impl}). It receives a unique identifier when it is created and keeps it for its lifetime.
A partition is identified by an isolation-key value, the event time's UTC day, and a retention class,
and each immutable file contains records from one partition. The table is append-only during ingestion,
with no row-level updates. At logical expiry (the class retention deadline), \system{} stops serving the
file and maintenance can remove its table membership. Query planning skips expired files and excludes
files due to expire within the plan horizon; a strict read is then refused as incomplete (\S\ref{sec:coverage}).
\system{} deletes no data files, including orphans: physical removal depends on the storage lifecycle
policy or an operator action.

\textbf{Components.} \system{} consists of a core for metadata, writing, manifest publication, planning,
and reading, shared by provider modules that integrate storage and key services. \system{} provides Apache
Beam transforms for ingestion, reads, and manifest publication. A Beam runner such as Google Cloud Dataflow
executes them (\S\ref{sec:whybeam}). Like Iceberg's Java API~\cite{icebergJavaApi}, \system{}'s core planner
and reader can also be called directly, without Beam; only this core read API can opt in to partial results
(\S\ref{sec:coverage}). When the host enables \system{}'s projector, external SQL engines such as BigQuery
read the same files (\S\ref{sec:external}).

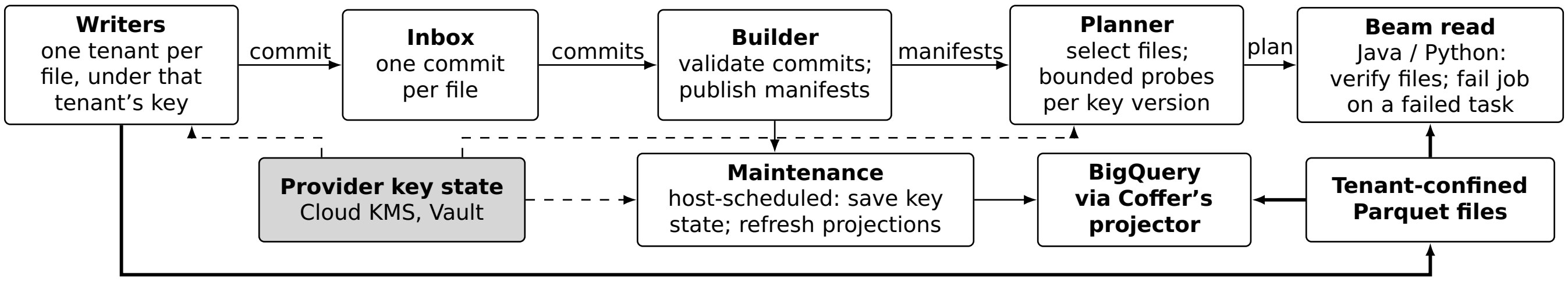
\begin{figure*}[t] \centering\begin{tikzpicture}[fig, comp/.style={figbox, text width=24.3mm, minimum
height=12.5mm}, lbl/.style={above, inner sep=0.6mm}] \node[comp] (w) at (13.25,0) {\textbf{Writers}\\one
tenant per file, under that tenant's key}; \node[comp, text width=20mm] (i) at (49.5,0) {\textbf{Inbox}\\one
commit per file}; \node[comp] (b) at (87.5,0) {\textbf{Builder}\\validate commits; publish manifests};
\node[comp] (p) at (127.5,0) {\textbf{Planner}\\select files; bounded probes per key version}; \node[comp,
text width=28mm] (r) at (162,0) {\textbf{Beam read}\\Java / Python: verify files; fail job on a failed
task}; \draw[figflow] (w) -- node[lbl] {commit} (i); \draw[figflow] (i) -- node[lbl] {commits} (b); \draw[figflow]
(b) -- node[lbl] {manifests} (p); \draw[figflow] (p) -- node[lbl] {plan} (r); \node[figbox, fill=black!16,
text width=28mm, minimum height=9.5mm] (ks) at (44,-15.3) {\textbf{Provider key state}\\Cloud KMS, Vault};
\node[comp, text width=36mm, minimum height=9.5mm] (m) at (91,-15.3) {\textbf{Maintenance}\\host-scheduled:
save key state; refresh projections}; \node[comp, text width=22mm, minimum height=9.5mm] (j) at (129.5,-15.3)
{\textbf{BigQuery via \system{}'s projector}}; \node[comp, text width=26mm, minimum height=9.5mm] (f)
at (162,-15.3) {\textbf{Tenant-confined Parquet files}}; \draw[figkey] (ks.east) -- (m.west); \draw[figkey]
([xshift=-8mm]ks.north) -- ++(0,2.2) -| ([xshift=8mm]w.south); \draw[figkey] ([xshift=8mm]ks.north) --
++(0,2.2) -| ([xshift=-6mm]p.south); \draw[figflow] (b.south) -- (b.south |- m.north); \draw[figflow]
(m) -- (j); \draw[figdata] (f) -- (j); \draw[figdata] (f.north) -- (r.south); \draw[figdata] (w.south)
-- (w.south |- 0,-23.8) -- (f.south |- 0,-23.8) -- (f.south); \end{tikzpicture} \caption{\system{} confines
each tenant's files and acts on key state at writes, at plans, and in a host-scheduled maintenance job
that refreshes the projection from the manifests for external SQL engines, which do not call the planner.
Thin solid arrows carry metadata, thick arrows file data. Dashed arrows carry provider observations. Writers
apply the write protocol (\S\ref{sec:writes}). The planner refuses an incomplete Beam request. Callers
of the core API can opt in to results with explicit exclusions.} \label{fig:arch} \Description{Writers
send file commits through an inbox to the builder, which validates commits and publishes manifests. The
planner selects files and probes key versions; the Beam read verifies files and fails the job if a task
fails. Provider key state independently informs the writers' write protocol, the planner's refusal of
an incomplete Beam request, and a host-scheduled maintenance job that saves key state. Thin arrows between
components carry metadata; thick arrows carry file data from the writers to the common tenant-confined
Parquet files and from those files to the Beam read and to BigQuery, which reads the files itself using
the metadata, a projection, that Coffer's projector publishes. A maintenance job refreshes that projection
from the manifests that the builder publishes; a thin arrow leads from the builder to the maintenance
job.} \end{figure*}

\textbf{Data flow.} Writers create the files. File metadata records each file's identity, retention, integrity,
and tenant-key dependency. Publication makes a consistent version of the table available to readers (Section~\ref{sec:impl}).
To read, the host authorizes the caller and supplies the requested scope of tenants, retention classes,
and event time; the planner, which runs before a job is submitted, validates that scope, pins the published
metadata version it read, selects the exact stored version (generation) of each matching file, and issues
a time-limited plan. Figure~\ref{fig:arch} shows the control points along the data path and where each
uses the key dependency model (\S\ref{sec:evidence}). \ignorespaces

\subsection{Trust and custody boundaries} \label{sec:trust} \textbf{Trust.} \system{}'s components, the
host's authorization service, the object store, and the key service are trusted to follow their interfaces,
and authentication, authorization, and audit are left to the host and the cloud's IAM. \system{} handles
failures, races, and misconfiguration within that model; it does not defend against malicious insiders
who can read plaintext. Tenant identifiers, counts, timestamps, filter-column bounds, and key references
are metadata outside the tenant key's protection.

\textbf{Custody.} The host selects one content-encryption mode per table and, for independent tenant control
in the \emph{keyed} modes (those with a tenant key), binds each tenant to its own key (\S\ref{sec:landscape};
\S\ref{sec:evidence} tabulates them). \emph{CMEK} is the default and has the most complete feature set:
the storage service encrypts each file under the tenant's key in Cloud KMS, and both Beam engines and
external SQL engines read the files. With \emph{envelope encryption}, \system{}'s workers encrypt each
file and have its data key wrapped under the tenant's key, in Cloud KMS or, for HYOK, in a Vault that
the customer operates; such files are ciphertext to external SQL engines, so \system{} reads them through
its core reader, which Beam also uses. HYOK is supported, but was evaluated only in small qualification
runs on Dataflow, which showed its writes, reads, and a Vault-wide cut-off working (\S\ref{sec:cloud}).
The cloud provider's default encryption, under provider-managed keys that no tenant controls, gives a
customer no cut-off and serves here only as a contrast.

\system{} observes keys; it does not manage them. It never creates, rotates, disables, or destroys a key
or changes who may use it: the key service stays the only authority on a key's state and on whether decryption
succeeds. \system{} only records the key version that the provider reports for each file (\S\ref{sec:evidence})
and reacts, in its own paths, when \emph{the provider refuses use of the tenant's key}, whether the tenant
disabled or destroyed the version or revoked the service's access; these cases differ in what the refusal
says, when it starts, and whether it can be reversed. No refusal recalls plaintext already released, DLQ
messages outside the customer's key, caches, or models trained on the data.

\subsection{Design challenges} \label{sec:challenges} Five challenges separate per-object keys from a
usable lakehouse; \system{} addresses each. \emph{Per-tenant key-state changes in a shared table.} The
object store can encrypt each file under its tenant's key, but it does not define what the system should
do when that key becomes unusable while the table is in use: whether other tenants' writes continue, whether
a read that needs the tenant's files is refused or reports them as missing, and when published metadata
stops listing them. An Iceberg table partitioned by tenant, with each file under its tenant's key, would
confine files to tenants and could carry per-file key material, but the format does not specify which
files a key-state change concerns or how each path should respond. SalesforceDB provides tenant-specific
fragment encryption in shared-table OLTP~\cite{agrawal2026salesforcedb}; \system{} specifies how a lakehouse
with tenant-exclusive Parquet files and recorded key versions handles customer-key unavailability across
ingestion, strict and opt-in reads, an external SQL projection, and destruction reporting. Section~\ref{sec:protocol}
traces a key-state change through each path. \emph{Columnar encoding.} Parquet's modular encryption keys
files or columns, not rows (\S\ref{sec:setting}). \system{} therefore confines each file to one tenant
and keys whole files. \emph{Shared metadata.} A manifest describes every tenant's files and lies outside
every tenant's key. In a lakehouse it normally stores each file's minimum and maximum values per column,
and such values are data: the bounds of a \texttt{prompt} column come from two prompts. In \system{} the
table's owner decides what manifests may hold, by declaring the \emph{sensitive} columns, whose values
never reach a manifest or other metadata outside the tenant's key, and the \emph{filter} columns, the
only columns whose per-file minimum and maximum a manifest records, so that reads can skip files; a column
cannot be both. Besides these bounds, a manifest holds each file's tenant, event-time range, and retention
class outside the tenant's key. Within a file, the writer keeps no statistics, dictionary, or bloom filter
for a sensitive column. \emph{Key-service load.} Iceberg and S3 Tables protect files under one table-scoped
customer-managed key, so few key-service calls serve many files \cite{icebergEncryption,s3TablesKms};
with a key per tenant, every new file needs key-service operations of its own (four to six per file in
our runs, \S\ref{sec:e1}). \system{} therefore groups each tenant's rows into files of that tenant alone,
so key calls grow with files, not rows. In CMEK mode Cloud Storage makes these calls; a writer passes
it only the name of the tenant's bound key (\S\ref{sec:evidence}). \emph{Small files.} Streaming ingestion
already produces small files, and one tenant per file makes them smaller. \system{} batches input by tenant
partition; compaction is experimental (\S\ref{sec:compaction}).

\section{Data Processing and Engine Integration} \label{sec:engines} \system{}'s table format does not
depend on a processing framework, but its distributed data processing is built on Apache Beam (\S\ref{sec:whybeam}).
External SQL engines provide interactive SQL (\S\ref{sec:external}). Table~\ref{tab:paths} compares the
paths. \subsection{Apache Beam as the processing framework} \label{sec:whybeam} \system{} builds on Beam
for two reasons: portability across engines and, as an extension, AI pipelines.

\emph{Portability across engines.} \system{}'s ingestion and reads are Beam transforms that a host puts
into its own pipelines. A Beam pipeline is written once, and a runner executes it on the host's engine,
such as Dataflow, Flink, or Spark itself~\cite{beamOverview,beamAbout,beamSparkRunner}, so one implementation
of \system{} can serve hosts on different engines. Spark's APIs tie pipelines to its engine~\cite{sparkOverview}.
We chose Beam for reach across engines, not for speed. A 2019 benchmark measured performance penalties
against three streaming engines' native APIs~\cite{hesse2019beam}. Beam's runners scale data-parallel
work, but they differ in the features they support~\cite{beamCapability}. We evaluated \system{} on Dataflow
(Table~\ref{tab:paths}).

\emph{AI pipelines.} Multi-language pipelines extend the transforms across SDKs (\S\ref{sec:beam}). In
supported test configurations, a Python pipeline can read the canonical data layer through \system{}'s
verified read, which checks each file's integrity and key before returning rows (Section~\ref{sec:impl}),
and apply machine learning to it in the same job, for instance with Beam's \texttt{RunInference} transform~\cite{beamMl}.

\subsection{External SQL engines} \label{sec:external} Interactive SQL, joins, and aggregations go to
external SQL engines. Such an engine reads \system{}'s files through published Iceberg metadata, without
\system{}'s planner or reader. After a manifest build, the projector publishes Iceberg metadata over storage-service-encrypted
files in \emph{indefinite-retention} classes, whose files have no expiry deadline. BigQuery, our main
evaluated external engine (Section~\ref{sec:eval}), reads the same canonical Parquet files. Queries fail
on a key refusal; refreshes omit files under versions observed unusable (\S\ref{sec:cutoff}). SQL results
do not report omissions; opt-in \system{} reads do (\S\ref{sec:coverage}). Before trusting totals, check
projection lag and exclusion counts; use strict reads for completeness. For an experiment with Trino~\cite{trinoIceberg484}
(release~484), we published the Iceberg projection once; Trino queried \system{}'s files through that
projection without a refresh (\S\ref{sec:layouts}). \begin{table}[!htb] \caption{Engine paths and how
key state reaches them. Provider enforcement also applies on both paths.} \label{tab:paths} \centering\footnotesize\setlength{\tabcolsep}{3pt}
\begin{tabular}{@{}L{21.5mm}L{23mm}L{33mm}@{}} \toprule Path & Engines & Key state reaches the path through\\
\midrule Beam transforms and the planner & Dataflow (cloud runs); Flink (local compatibility test) & writes:
the provider's answer to each file create or key wrap; reads: a bounded probe sequence for each distinct
key version among the surviving files\\ \midrule Projection, refreshed by maintenance & BigQuery (cloud
runs); Trino (cloud run, no refresh) & key-version states that maintenance saves and applies at the next
refresh. SQL results omit excluded files without notice; projection status counts them\\ \bottomrule\end{tabular}
\end{table}

\section{Key Dependency Model and Per-Tenant Control} \label{sec:protocol} \ignorespaces\subsection{Running
example and goals} \label{sec:problem} \textbf{Running example.} An AI service provider keeps its tenants'
interactions, in an indefinite-retention class (\S\ref{sec:external}), in one table whose \texttt{prompt}
and \texttt{response} columns are declared sensitive. Two tenants, Acme and Globex, each have a distinct
Cloud KMS key used by the storage service. Initially one version of Acme's key protects all its files
and serves new writes. One streaming job ingests every tenant's records, a nightly evaluation job reads
Acme's and Globex's rows together through \system{}, and analysts query the table from BigQuery. One day
Acme cuts the AI service off, by disabling its key version or revoking the storage service's access to
it; weeks later it destroys that key version. Table~\ref{tab:before} contrasts what then happens with
per-file keys but no protocol and with \system{}. \ignorespaces

\textbf{Goals.} Each path should treat a \emph{key-state change} (a key version disabled, re-enabled,
or destroyed, or the service's access to the key removed or restored, as the provider reports or enforces
it) as a fact about the affected tenant's files: \emph{(G1) write disposition:} By default, the writer
retries Acme's failed batch or sends its input to the DLQ, while Globex's batches can continue. An explicit
drop setting counts and logs discarded input for every tenant whose refusal matches. \emph{(G2) explicit
coverage:} When planning observes Acme's version as unusable, the Beam read refuses the request. A caller
using the core API's opt-in mode can receive Globex's rows together with the files excluded and the reason
for each exclusion. \emph{(G3) external visibility:} A key-aware projection omits files after maintenance
observes their version as unusable and refreshes it; query results do not report the omission (\S\ref{sec:cutoff}).
A grant removal can leave the version enabled and surface only at file access. \emph{(G4) key-state report:}
The operator can inspect the key-version states observed for Acme, any gaps in the evidence, and the destruction
verdict. Section~\ref{sec:properties} gives the conditional guarantee for each goal.

\begin{table}[t] \caption{Acme cuts off the AI service. The baseline batches by arrival. \system{} batches
by partition with its default policy, a configured DLQ, and optional BigQuery projection.} \label{tab:before}
\centering\footnotesize\begin{tabular}{L{19mm}L{24mm}L{28mm}} \toprule Situation & Per-file keys alone
& With the protocol\\ \midrule Acme's key disabled during ingestion (G1) & an arrival batch mixing both
may fail and retry; Globex stalls & Acme's refused batch goes to the DLQ with its input at once; Globex's
batches can continue\\ Core query over both tenants after the planner observes Acme's disable (G2) & may
be refused with no reason, or Globex alone may look complete & refused with Acme's reason; on request,
Globex's rows are returned and Acme's files listed as skipped\\ Acme revokes the storage service's grant
(G1) & looks like an outage; the batch may fail repeatedly & the denied create counts as a transient key
error (\S\ref{sec:writes}): Acme's batch is retried three times, then its input goes to the DLQ\\ Analysts
query BigQuery after disable (G3) & A direct external table can still reference Acme's files. A query
can fail. & After maintenance observes the disable and refreshes the projection, it omits Acme's affected
files.\\ ``Is our data unreadable?'' (G4) & no inventory-based verdict & observed key-version states and
a destruction verdict; \texttt{INCOMPLETE} gives reasons\\ \bottomrule\end{tabular} \end{table}

\subsection{The key dependency model} \label{sec:evidence} \textbf{Configuration: the binding.} The host
binds each tenant to one key, and a writer resolves the binding whenever it creates a file for that tenant,
so a file inherits its key from its tenant through ingestion; no writer or file chooses a key. The binding
is host configuration, not table metadata; a \emph{static selector} can look up the tenant's key in a
configured map. Rotation adds a version to the bound key, and rebinding selects another key. Table~\ref{tab:keymodes}
lists the key modes (\S\ref{sec:trust}).

\begin{table}[t] \caption{Tenant-keyed modes and the source of the key version that a file's commit records.
Here BYOK means CMEK with key material imported into Cloud KMS. In HYOK, \system{}'s worker calls the
customer-operated Vault to wrap the file's data key. CSEK, a raw customer-supplied key passed with each
request, is not supported.} \label{tab:keymodes} \centering\footnotesize\setlength{\tabcolsep}{3pt} \begin{tabular}{@{}L{15.5mm}L{19mm}L{14mm}L{28mm}@{}}
\toprule Mode & Key held in & Encrypts & Recorded version comes from\\ \midrule CMEK (default) & Cloud
KMS & storage service & the created object's metadata\\ BYOK & Cloud KMS, imported material & storage
service & as CMEK\\ Envelope, Cloud KMS & Cloud KMS & \system{} worker & the key service's wrap response\\
Envelope, Vault (HYOK) & customer-operated Vault & \system{} worker & the version prefix of the wrapped
data key\\ \bottomrule\end{tabular} \end{table}

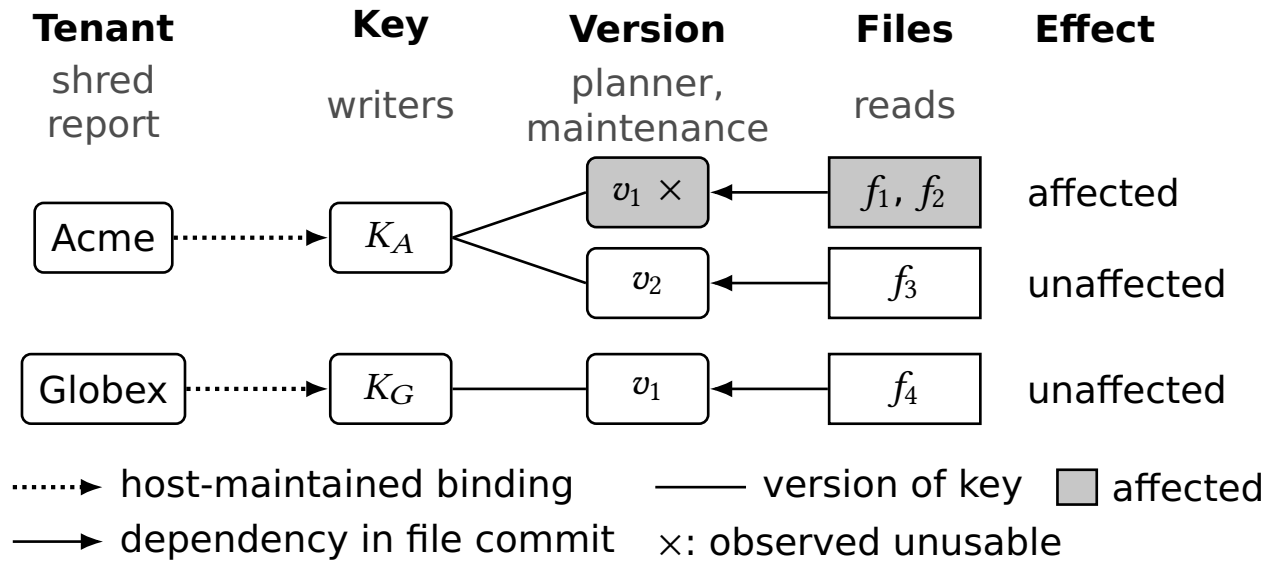
\begin{figure}[t] \centering\begin{tikzpicture}[fig, n/.style={figbox, minimum height=4.6mm, minimum width=8mm},
f/.style={draw, inner sep=1.1mm, minimum height=4.6mm, minimum width=10mm}, hit/.style={fill=black!22},
bind/.style={figflow, densely dotted, line width=0.8pt}, txt/.style={anchor=west, inner sep=0pt}, obs/.style={align=center,
inner sep=0pt, text=black!70}] \node[fighead] at (5,23.4) {Tenant}; \node[fighead] at (24,23.4) {Key};
\node[fighead] at (41,23.4) {Version}; \node[fighead] at (58,23.4) {Files}; \node[fighead, anchor=west]
at (66,23.4) {Effect}; \node[obs] at (5,18.3) {shred\\report}; \node[obs] at (24,18.3) {writers}; \node[obs]
at (41,18.3) {planner,\\maintenance}; \node[obs] at (58,18.3) {reads}; \node[n] (A) at (5,9.5) {Acme};
\node[n] (KA) at (24,9.5) {$K_A$}; \node[n, hit] (A1) at (41,12.5) {$v_1\ \times$}; \node[n] (A2) at (41,6.5)
{$v_2$}; \node[f, hit] (f12) at (58,12.5) {$f_1$, $f_2$}; \node[f] (f3) at (58,6.5) {$f_3$}; \node[n]
(G) at (5,-0.5) {Globex}; \node[n] (KG) at (24,-0.5) {$K_G$}; \node[n] (G1) at (41,-0.5) {$v_1$}; \node[f]
(f4) at (58,-0.5) {$f_4$}; \node[txt] at (66,12.5) {affected}; \node[txt] at (66,6.5) {unaffected}; \node[txt]
at (66,-0.5) {unaffected}; \draw[bind] (A)--(KA); \draw[bind] (G)--(KG); \draw(KA.east)--(A1.west); \draw(KA.east)--(A2.west);
\draw(KG.east)--(G1.west); \draw[figflow] (f12)--(A1); \draw[figflow] (f3)--(A2); \draw[figflow] (f4)--(G1);
\draw[bind] (-1,-7) -- (5,-7); \node[txt] at (6,-7) {host-maintained binding}; \draw(41.5,-7) -- (47.5,-7);
\node[txt] at (48.5,-7) {version of key}; \node[draw, hit, minimum width=2.6mm, minimum height=2.3mm,
inner sep=0pt] at (69.4,-7) {}; \node[txt] at (71.6,-7) {affected}; \draw[figflow] (-1,-10.6) -- (5,-10.6);
\node[txt] at (6,-10.6) {dependency in file commit}; \node[txt] at (41.5,-10.6) {$\times$: observed unusable};
\end{tikzpicture} \caption{The graph derived from the key dependency model of the running example. Host-maintained
bindings give the tenant-to-key edges, and file commits the file-to-version edges. Gray labels name the
path that observes key state at each level, from the provider's key metadata or a refused use (Table~\ref{tab:kdg}).
After Acme rotates its key, with $v_1$ observed unusable (here by a plan's probe), only $f_1$ and $f_2$,
the files that record it, are affected. Each path observes usability for itself, and no observation rewrites
a commit.} \label{fig:keylife} \Description{Under the column headings, gray labels name the observing
paths: the shred report for a tenant, writers for a key, the planner and maintenance for a version, and
reads for files. Acme is bound to key K A, with versions v1 and v2; Globex is bound to key K G. Files
f1 and f2 record a dependency on Acme's v1, f3 on Acme's v2, and f4 on Globex's v1. Acme's v1 is observed
unusable: it and f1 and f2 are shaded, while f3 and Globex are unaffected. Dotted arrows are host-maintained
bindings, unarrowed lines connect keys to versions, and solid arrows are the dependencies in file commits,
pointing from files to their recorded versions.} \end{figure}

\textbf{Records and the derived graph.} When a keyed file is written, its commit records the file's tenant
and its \emph{key dependency}: the key reference from the binding and, for keys in Cloud KMS or Vault
(Table~\ref{tab:keymodes}), the exact key version that the provider reports having used. No key-state
change rewrites a commit. Together the bindings and commit records define a graph over tenants, keys,
key versions, and files. Figure~\ref{fig:keylife} shows the graph for a variant in which Acme has rotated
its key. A binding identifies the key for a tenant's next write. For such keys, a commit identifies the
tenant and exact key version for an existing file. Each path follows the dependencies it needs. Rotation
and rebinding leave existing files under their recorded versions. Reading them still requires provider
access and admission of the old key ring or Vault mount. Like K9db's data ownership graph~\cite{dakalbab2023k9db},
it ties data to an owner, but each file has exactly one owner, and the graph follows from commit records,
not from a declared schema.

\textbf{Protocol.} Each path \emph{observes} usability separately, with no shared component for key decisions,
and maintenance saves dated observations for projection refresh. The protocol applies one rule on every
path: each observation, from the provider's key metadata or a refused use, attaches to the node where
it was made. Writers act on the current batch; planners, readers, and maintenance use the commit records
to identify the affected files; the shred report checks the tenant's key set (Table~\ref{tab:kdg}). An
observation is not a guarantee: a probe cannot prevent a later revocation, and only the provider enforces
decryption.

\begin{table}[t] \caption{Where each path observes key state and how it uses the observation. A writer
acts on the current batch. Other paths use recorded file dependencies or the tenant's key set.} \label{tab:kdg}
\centering\footnotesize\setlength{\tabcolsep}{3pt} \begin{tabular}{@{}L{14.5mm}L{24mm}L{11mm}L{28mm}@{}}
\toprule Path & Observation & Node & Reaction\\ \midrule Writer (\S\ref{sec:writes}) & the provider fails
a file create or a key wrap & key & the tenant's batch is retried, sent to the DLQ, or, by an explicit
setting, dropped and counted\\ Planner (\S\ref{sec:coverage}) & a probe of key metadata & key version
& unusable or unresolved versions exclude their files; strict requests fail, and opt-in core reads report
exclusions\\ Read (\S\ref{sec:coverage}) & the provider refuses a read or an unwrap & file & the task
fails and coverage is incomplete\\ Maintenance (\S\ref{sec:cutoff}) & saved states of the versions in
the deployment's key rings & key version & the refreshed projection omits files under versions observed
unusable\\ Shred report (\S\ref{sec:shred}) & two attempts to enumerate the versions of each key in scope
& tenant & observed states and a destruction verdict, with reasons if evidence is incomplete\\ \bottomrule\end{tabular}
\end{table}

\phantomsection\label{sec:properties}\textbf{Properties, assumptions, and guarantees.} The protocol relies
on three table properties. \emph{(I1) File confinement} (file to tenant)\emph{:} each admitted file contains
records from one isolation key and, in keyed modes, is created under the key resolved for that tenant;
writers enforce this, and \system{} readers verify it when they decode. \emph{(I2) Key evidence} (file
to key version)\emph{:} In the modes of Table~\ref{tab:keymodes}, commit validation checks the key reference
and exact version that the writer recorded, without calling the key service. A \system{} read opens the
recorded object generation. For CMEK it checks the object's actual key against the key policy stored with
the object and the key rings the deployment admits. For envelope encryption it verifies the file's authenticated
key header before unwrapping the data key (Section~\ref{sec:impl}). \emph{(I3) Key exclusivity} (key to
tenant)\emph{:} no key ever serves two tenants, an operational assumption. The static selector rejects
duplicate references in its current bindings; other launch paths and key aliases can permit sharing, which
the shred report only flags when file records show one key reference for several tenants. Under I1--I3,
every file in a keyed table depends on one key version belonging to one tenant, so an observation at a
node concerns one tenant's files.

The protocol also assumes correct authorization and provider APIs, linearizable conditional object operations,
and complete deployment of protocol-aware components. Under these assumptions the design supports one
conditional guarantee toward each goal of \S\ref{sec:problem}. \emph{Failure scope (G1):} on streaming
input, a key failure is handled within the affected tenant's batch, by retry, the DLQ, or an explicitly
configured, counted, and logged drop (\S\ref{sec:writes}). \emph{Coverage (G2):} no \system{} read reports
complete coverage if a requested live file that survives pruning is excluded or a planned task is unread
(\S\ref{sec:coverage}). \emph{Visibility (G3):} each path responds to the key state that its own provider
operation reveals (\S\ref{sec:cutoff}). \emph{Audit scope (G4):} the report's verdict covers only the
tenant's inventory and key set as observed (\S\ref{sec:shred}). These are arguments, not machine-checked
proofs, and they scope key decisions only: independent key control does not imply independent jobs, compute,
metadata, API quotas, or failure domains.

\subsection{Writes: key failures and general failures} \label{sec:writes} 
\begin{figure}[t] \centering\begin{tikzpicture}[fig, b/.style={figbox,inner xsep=0.5mm,inner ysep=0.2mm,outer
sep=0pt}, rowtext/.style={inner sep=0pt,outer sep=0pt}, arrowlabel/.style={midway,above,inner sep=0.3mm}]
\node[b,minimum width=14.6mm,minimum height=6.2mm] (msg) at (7.6,0) {Input\\messages}; \node[b,minimum
width=34mm,minimum height=6.2mm] (batch) at (37,0) {Batch by tenant partition,\\keeping original messages};
\node[b,minimum width=15mm,minimum height=3.6mm] (file) at (68,0) {File write}; \draw[figflow] (msg.east)
-- (batch.west); \draw[figflow] (batch.east) -- (file.west);

\node[b,fill=black!8,minimum width=29.6mm,minimum height=12mm] (cls) at (68,-12.2) {}; \node[rowtext]
at (68,-8.2) {\figtt{DISABLED\_KEY}}; \node[rowtext] at (68,-12.2) {\figtt{TRANSIENT\_KEY\_ERROR}}; \node[rowtext]
at (68,-16.2) {\figtt{OUTAGE / OTHER}}; \draw[figflow] (file.south) -- node[midway,right,inner sep=0.4mm]{failure}
(cls.north);

\node[b,anchor=east,minimum width=13.6mm,minimum height=6.6mm] (dlq) at (34.5,-10.2) {DLQ\\(originals)};
\node[b,anchor=east,minimum height=3.4mm] (retry) at (34.5,-16.2) {Always retry}; \node[b,minimum width=16mm]
(host) at (8.3,-10.2) {Host\\re-ingestion\\(optional)};

\draw[figflow] (53.2,-8.2) -- node[arrowlabel]{at once} (34.5,-8.2); \draw[figflow] (53.2,-12.2) -- node[arrowlabel]{after
3 retries} (34.5,-12.2); \draw[figflow] (53.2,-16.2) -- (34.5,-16.2); \draw[figflow,dashed] (dlq.west)
-- (host.east); \end{tikzpicture} \caption{Default handling of streaming write failures with a DLQ. Without
a DLQ, retry is the default.} \label{fig:writeclass} \Description{Input messages are batched by tenant
partition, and each batch keeps its original messages. A failed file write falls into one of three classes.
With a dead-letter queue, a disabled-key failure sends the batch's original messages to the queue at once,
a transient key error does so after three retries, and an outage or other failure is always retried. A
dashed arrow shows the optional separate ingestion that the host may run from the queue into the table.}
\end{figure}
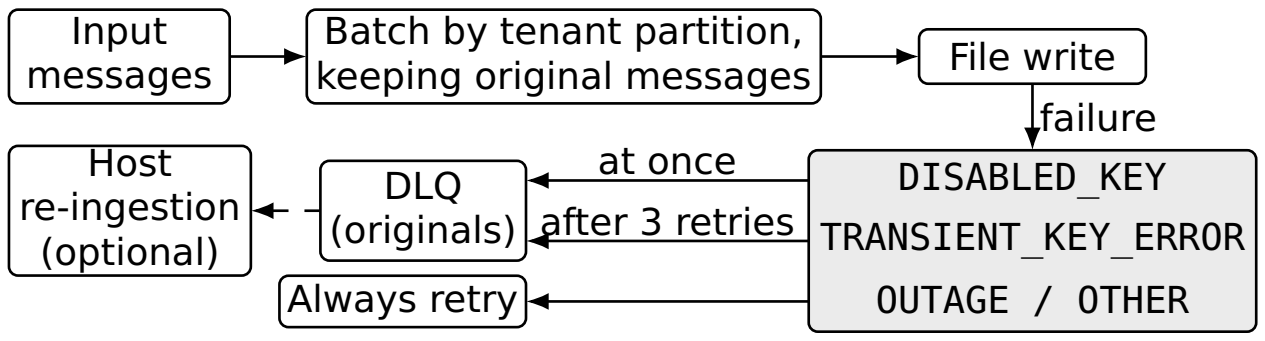

If Acme's disabled key blocks
a file write, per-tenant streaming batches let Globex continue (Figure~\ref{fig:writeclass}). The key
dependency model classifies failures by evidence about the batch's bound key. \begin{itemize} \item\texttt{DISABLED\_KEY}:
the provider reports the tenant's key as disabled (or scheduled for destruction or destroyed). \item\texttt{TRANSIENT\_KEY\_ERROR}:
another error tied to the tenant's key that may clear, such as a permission or policy denial. A denied
Cloud Storage create (HTTP~403) on a keyed table is also placed in this class whatever its cause, because
the response names no key. \item\texttt{OUTAGE / OTHER}: any other failure, such as a storage outage.
\end{itemize}

By default, with no DLQ, the runner retries a failed write. A batch (bounded) job fails at the runner's
retry limit. A streaming job keeps retrying while the source or runner holds the input: nothing is dropped,
and it is written once the failure clears.

Optionally, the host adds a DLQ, such as a Pub/Sub topic, to a streaming job. Under the default policy
of Figure~\ref{fig:writeclass}, the writer sends the original messages of a batch that failed on its key
to the DLQ and continues. Messages refused by a disabled key carry the reason \texttt{KEY\_REVOKED}. The
host can change the actions of the two key classes, for example to drop rows; \texttt{OUTAGE / OTHER}
is always retried. The DLQ belongs to the host and is outside \system{}'s scope: like the source queue,
it holds the original input, not under the tenant's key.

\subsection{Plans and reads: probes at key versions} \label{sec:coverage} The evaluation job's plan covers
Acme and Globex, and returning Globex's rows alone would look complete, so the core read API checks and
reports coverage at planning and completion.

\emph{Probe key versions, not files.} The planner follows the model upward from the files that remain
after pruning: it runs a bounded probe sequence of the provider's key metadata for each distinct key version
among the surviving files. The files below an unusable version are excluded with \texttt{KEY\_UNUSABLE},
and those below a version whose state is unresolved within the deadline with \texttt{KEY\_UNKNOWN}. \system{}
allows up to 8 concurrent probe requests per plan and 64 live probes per process. The probe deadline is
the shorter of 30\,s and the plan's remaining lifetime. When the shared probe budget is exhausted, unrelated
requests can see unknown states.

\emph{Refuse by default; skip only on request.} By default a request is \emph{strict}: it requires every
requested live file that survives pruning and is refused with the reason if the planner excludes any,
such as a file under an unusable or unknown key version. Only an opt-in core read accepts a plan with
exclusions. It returns the rows it can read, here Globex's, with a coverage report that lists each skipped
file and each planned task's outcome with its reason. A plan over Globex alone never probes Acme's key.
A read task can still fail after planning, for example when the provider refuses one file; the Beam read,
which is always strict and streams verified rows, then fails the job. Rows already emitted are not recalled.
External SQL engines do not call the planner and are outside this coverage contract (\S\ref{sec:cutoff}).
\ignorespaces

\subsection{Key-state changes over time} \label{sec:cutoff} A key-state change alters what the paths observe,
never the records. Acme's disable takes effect on each path independently, when that path next meets the
key. Writers meet it when the provider fails a write. By default, a worker then skips writes under a disabled
key for up to 60\,s (its refusal cache), which can delay recovery. The planner can observe the disable
when a surviving file requires a probe of Acme's version. A previously issued plan keeps its deadline,
but the provider can refuse a read sooner. The analysts' BigQuery queries see the file set published by
the last refresh. Before that set changes, a provider refusal at file open can fail a query that also
needs other tenants' files. Once maintenance has observed the new state, saved it, and refreshed the projection
(\S\ref{sec:external}), the projection excludes the files under unusable versions and holds back those
under versions not yet observed. With the static selector, maintenance checks only the deployment's own
rings, the bound keys' rings, the only ones \system{} admits; a file can stay listed unchecked after its
tenant is rebound to another ring, which no cloud run did. Budgets, failures, and caches can extend the
delay beyond one maintenance cycle. Removing a data-use grant leaves the version enabled, so plan probes
and projections do not detect it, although the provider fails the data operation. Recovery requires re-enabling
the version or restoring the grant. Propagation and caches can delay access, and an omitted file can reappear
in BigQuery after a successful refresh.

A customer's cut-off requires provider denial of every version protecting the tenant's files and of the
key that current writers use, so disabling one historical version is insufficient. In Figure~\ref{fig:keylife},
disabling version $v_1$ of Acme's key affects $f_1$ and $f_2$. Acme's $f_3$ depends on $v_2$ (\S\ref{sec:e2}
tests this case). Because Cloud KMS primary-version changes are eventually consistent \cite{gcpKmsConsistency},
\system{}'s operational rule keeps a former primary enabled for at least 24 hours after rotation and longer
while writers still report its use or its files must remain readable; 24 hours is a precaution, not a
universal propagation guarantee.

A disable leaves the source manifests and data objects intact. An upload opened before a disable may
still finish, and the builder publishes admissible commits regardless of key usability, so, for key state,
the planner and the provider, not the builder, govern reads.

\phantomsection\label{sec:shred}\textbf{The report on a tenant's keys.} Weeks later Acme destroys its
key version and asks whether its data is unreadable. The read-only shred report covers one tenant of one
table outside the experimental stateless maintenance mode (Section~\ref{sec:impl}). It checks the tenant's
\emph{key set}: the keys found in the inventory, bound to the tenant now, or supplied by the operator.
It reports the version states it can establish and identifies gaps, such as unlisted key versions. \texttt{COMPLETE}
requires complete inventory evidence, matching object listings at the run's start and end, and destruction
of every relevant version at both checks or supported proof of key deletion. \texttt{PROVEN} denotes provider-reported
destruction of inspected, non-reimportable Cloud KMS versions; \texttt{RECOVERABLE} denotes recovery potential
or insufficient proof. The report is bounded evidence about the inventory observed during its run, not
a certificate of legal erasure.

\section{Implementation} \label{sec:impl} \system{} implements the core facilities of a lakehouse (\S\ref{sec:lakehouse})
in its own metadata format. It builds on Beam, parquet-java, Calcite~\cite{begoli2018calcite}, the Iceberg
library, and Tink's streaming AEAD~\cite{tinkStreamingAead}.

\textbf{Ingestion.} The write is a Beam transform for bounded and unbounded input, with sources for Pub/Sub
and for Avro and Parquet files. It admits each row under the table's schema and derives its partition.
On unbounded input it groups rows by partition, so a batch holds one tenant's rows. Streaming ingestion
bounds each batch by size and time. The transform writes each batch into files under that tenant's key
(\S\ref{sec:writes}). In the default delivery mode, recording a file for publication is idempotent when
the runner replays stable input.

\textbf{Storage.} A data file is a ZSTD-compressed Parquet file of at most 256\,MiB. Its columns carry
field identifiers that \system{} never reuses, so a reader decodes each file under the schema version
it was written with. Schema evolution is additive, and a column's sensitive tag cannot change. Table metadata
uses immutable manifest parts; each publication is a consistent version of the table, and a plan keeps
the version it read; time travel and rollback are not supported.

\textbf{Encryption at rest.} One store interface hides the key mode (Table~\ref{tab:keymodes}). The CMEK
store names the tenant's key on each create and makes no cryptographic key call itself. The envelope store
encrypts each file under a fresh 256-bit data key with a streaming AEAD and prefixes an authenticated
header that holds the key reference, the exact wrapping version, and the wrapped data key; Cloud KMS or
a Vault Transit mount wraps and unwraps the data key. Creates and reads refuse keys outside the key rings
or Vault mounts that the deployment admits.

\phantomsection\label{sec:compaction}\textbf{Table management.} Two components maintain metadata on the
host's schedule, and neither reads data files. The \emph{manifest builder} validates file metadata without
reading data or calling the key service, rejects inadmissible commits with a reason, and publishes table
changes atomically despite concurrent updates. No reported run used the Beam manifest build. Publication
is batched: a new file becomes readable only after the next scheduled build, not when its writer finishes;
per-write commits are future work.

\system{}'s \emph{projector} (\S\ref{sec:external}) reads \system{} metadata and publishes Iceberg metadata
over eligible files without reading Parquet data, with value bounds only for the event time and non-sensitive
filter columns. Before refreshing a CMEK table, the job lists the key versions in the deployment's own
key rings, within a call and time budget, and saves their states for the refresh to apply (\S\ref{sec:cutoff}).
Other actions expire files past retention and collect unreachable metadata. Compaction, experimental library
code, merges a tenant's small files with matching partition, schema, and key dependency, so no merged
file mixes tenants or keys (\S\ref{sec:c1}). It works only in an experimental stateless maintenance mode
that streaming ingestion, the projection, and the shred report do not support, and has no automatic trigger
or cloud evaluation. Experimental row-level deletion is also supported; like compaction, it deletes no
earlier data files, and their physical deletion is future work.

\textbf{External SQL engines.} External engines such as BigQuery read Iceberg metadata, so \system{}'s
projector publishes Iceberg metadata over \system{}'s own eligible Parquet files instead of making engines
read \system{}'s format. Related systems also publish Iceberg metadata over another format's files: Delta
Lake UniForm, Apache XTable, and Apache Paimon's Iceberg compatibility~\cite{deltaUniform,xtableInterop,paimonIceberg}.
\system{}'s projector additionally excludes files under key versions observed unusable (\S\ref{sec:cutoff}).
For an Iceberg projection (the \emph{projection}), BigQuery plans from its metadata and opens the Parquet
files itself. The projection's Iceberg partitions follow the table's (tenant, day, and retention class)
and, by default, include the raw tenant column, so a filter on the tenant column selects only that tenant's
files (\S\ref{sec:layouts}).

\textbf{Reading through Beam.} The planner descends the manifest tree from the current pointer, only into
pages that may match, prunes by tenant, retention class, day, event time, and filter-column bounds, and
probes key versions (\S\ref{sec:coverage}). It stores the approved plan and returns opaque references;
the pipeline graph carries only those, and workers never plan. The read transform redistributes the plan's
tasks across workers and reads one file per task: it opens the file's exact generation, checks its length
and SHA-256 checksum against the commit and its key against the admitted rings or mounts, decodes it under
the file's schema version, and checks every row's tenant and day. It emits schema-typed Beam rows and
is registered with a Beam expansion service, so, on supported test deployment profiles, a Python pipeline
expands the same Java transform (\S\ref{sec:whybeam}).

\textbf{Catalog.} \system{}'s own registry is the authority on which tables exist, and it needs no server:
one entry per table name points to the table currently created under that name. Tables are administered
from a command line, the Java SDK, or SQL DDL.

\textbf{Limitations.} A tenant's key protects whole files, so destroying a key cannot erase one data subject's
rows while keeping other subjects' rows in the same file. Projections exist only for indefinite-retention
classes and not for envelope tables, including HYOK tables. Governed exports of query results are experimental.

\section{Evaluation} \label{sec:eval} How does each path respond to a key-state change (\S\ref{sec:e2}
on a test machine, \S\ref{sec:cloud} in the cloud)? What does a shared table with a key per tenant cost
(\S\S\ref{sec:layouts}--\ref{sec:e1})? Experiments without a cloud service ran on one Apple M4 machine,
the \emph{test machine}. Their \emph{test keys} were held by a local key service that stands in for the
provider's, and in the planner sweeps key states were injected directly. All experiments used synthetic
data. Cloud runs used Cloud KMS software keys in CMEK mode unless stated, and they establish no propagation-time
guarantee. Our benchmark's cloud suites (\S\S\ref{sec:cloud}--\ref{sec:e1}) specified measurements and
expectations in advance. Most cloud results come from single runs; streaming ingestion ran on at most
two workers, and no cloud run used more than 100 tenant keys. On AWS, one bounded check wrote a two-tenant,
12-row table to S3 under per-tenant KMS keys and read it back through Glue and Athena; no key-state change
or key-aware projection ran on AWS.

\textbf{AI assistance.} Generative AI assisted \system{}'s implementation, evaluation design, harnesses
and orchestration, layout and key-cost analysis and figures, technical review, and manuscript drafting
and revision. The authors take responsibility for the methods, results, and conclusions.

\subsection{Per-file keys alone versus the key-control protocol} \label{sec:e2} Does the key-control protocol
of Section~\ref{sec:protocol} confine a refused key to its tenant? On the test machine, the other tenants'
writes continued, and a strict read over A and B was refused with the reason. With per-file keys alone,
every tenant's rows were held back, and such reads failed without a reason.

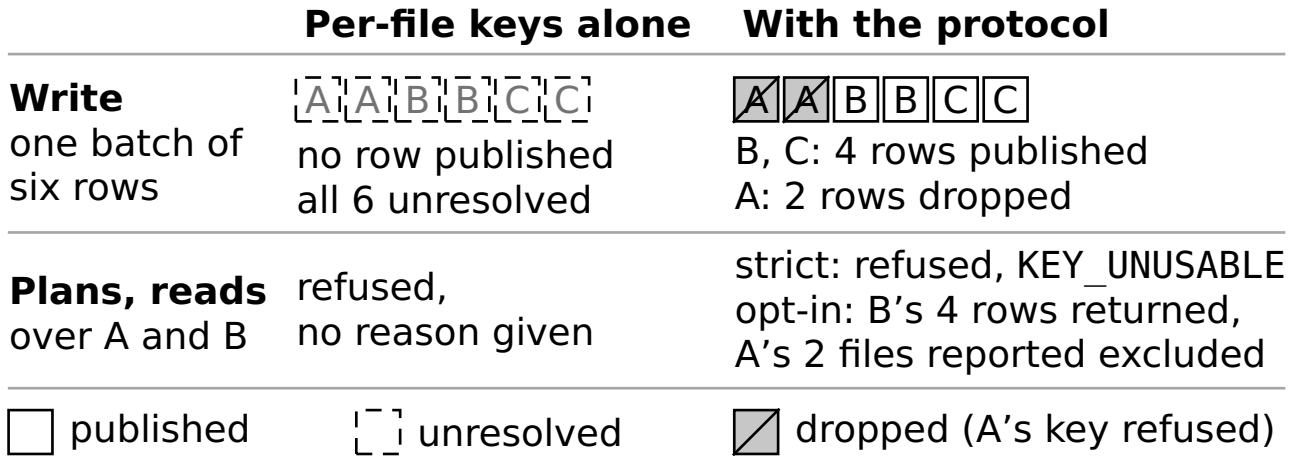
\begin{figure}[!htb] \centering\begin{tikzpicture}[fig, pub/.style={expmark}, unres/.style={expmark, densely
dashed, text=black!55}, drop/.style={expmark, exphit}] \node[fighead, anchor=west] at (19,24.2) {Per-file
keys alone}; \node[fighead, anchor=west] at (48,24.2) {With the protocol}; \draw[exprule] (0,22.4) --
(84.5,22.4); \node[exptxt] at (0,16.6) {\textbf{Write}\\one batch of\\six rows}; \foreach\i/\l in {0/A,1/A,2/B,3/B,4/C,5/C}
\node[unres] at (20.5+3.3*\i,19.4) {\l}; \node[exptxt] at (19,14.3) {no row published\\all 6 unresolved};
\foreach\i/\l in {0/A,1/A} {\node[drop] (d\i) at (49.5+3.3*\i,19.4) {\l}; \draw(d\i.south west) -- (d\i.north
east);} \foreach\i/\l in {2/B,3/B,4/C,5/C} \node[pub] at (49.5+3.3*\i,19.4) {\l}; \node[exptxt] at (48,14.3)
{B, C: 4 rows published\\A: 2 rows dropped}; \draw[exprule] (0,10.6) -- (84.5,10.6); \node[exptxt] at
(0,5.3) {\textbf{Plans, reads}\\over A and B}; \node[exptxt] at (19,5.3) {refused,\\no reason given};
\node[exptxt] at (48,5.3) {strict: refused, \figtt{KEY\_UNUSABLE}\\opt-in: B's 4 rows returned,\\A's 2
files reported excluded}; \draw[exprule] (0,0.3) -- (84.5,0.3); \node[pub] at (1.5,-2.6) {}; \node[exptxt]
at (4,-2.6) {published}; \node[unres] at (24.5,-2.6) {}; \node[exptxt] at (27,-2.6) {unresolved}; \node[drop]
(dl) at (49.5,-2.6) {}; \draw(dl.south west) -- (dl.north east); \node[exptxt] at (52,-2.6) {dropped (A's
key refused)}; \end{tikzpicture} \caption{Test-machine cases of \S\ref{sec:e2}: outcomes with per-file
keys alone and with the protocol when only A's test key was refused or disabled. The baseline write arm
combines arrival batching and its failure policy. Writes use two rows per tenant. The separate read fixture
holds four rows per tenant. Here the protocol arm drops A's rows. The streaming default is retry or the
DLQ (\S\ref{sec:writes}).} \label{fig:e2setup} \Description{A small table with two columns, per-file keys
alone and with the protocol, and two rows, a write batch of six rows and plans and reads over tenants
A and B. Each write cell shows the six rows of the batch as marks, two each for tenants A, B and C. With
per-file keys alone (combining arrival batching and its failure policy) all six marks are dashed: no row
is published and all 6 rows are unresolved. With the protocol, B's and C's four marks are solid, for 4
rows published, and A's two marks are shaded and struck through, for 2 rows dropped. For plans and reads
over A and B, per-file keys alone give a refusal with no reason; with the protocol the strict plan is
refused with KEY_UNUSABLE, and the opt-in read returns B's 4 rows and reports A's 2 files excluded. A
legend names the three marks: published, unresolved, and dropped because A's key was refused.} \end{figure}

We ran the same cases in two arms. The baseline, \emph{per-file keys alone}, is a build of \system{}
without the key-control protocol. It also batches by arrival and uses a different failure policy, so the
write result reflects tenant batching and the failure policy together, not the dependency records alone.
The protocol arm applies the read policies of \S\ref{sec:coverage} and, for writes, a policy that drops
a tenant's rows on a recognized disabled-key refusal. \system{}'s default streaming policy retries such
rows or sends them to the DLQ (\S\ref{sec:writes}), which \S\ref{sec:cloud} tests. Both write each tenant's
files under its key. Each case used a fresh table for tenants A, B, and C under test keys and refused
or disabled only A's key. Figure~\ref{fig:e2setup} shows the outcomes for a write batch and for a separate
read fixture. In a separate rotation fixture (Figure~\ref{fig:keylife}), with A's old version disabled,
the protocol arm's opt-in A/B read excluded only the two files under that version. Unresolved rows were
neither published nor recorded as dropped, which is not proof of loss. All reported runs met their predeclared
expectations (runs with instrumentation or checker failures were excluded).

\begin{figure*}[t] \centering\includegraphics[width=\textwidth]{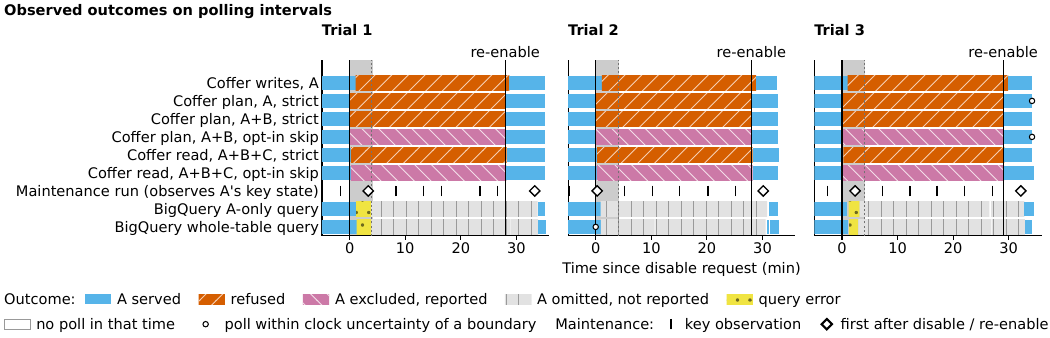}
\caption{Integrated run: all tested paths stopped serving A after disable and served A again after re-enable
(one run, three trials). Bars show poll slots or durations, not continuous observation. Writes span first
refusal to next commit. Times are not comparable across paths (\S\ref{sec:cloud}). Plans and reads use
the core read API. In the first 4\,min (shaded), writes were first refused after 61.0--63.9\,s, plans
covering A were refused (strict) or excluded A (opt-in) from 2.5--2.7\,s on, and reads from 13.5--14.5\,s.}
\label{fig:n8} \Description{One panel with nine rows: Coffer writes of A; strict plan over A; strict plan
over A and B; opt-in plan over A and B; strict read over A, B and C; opt-in read over A, B and C; maintenance
key observations; BigQuery A-only query; BigQuery whole-table query. It has three timelines, one per trial,
in minutes since disable. Strict paths refuse requests; opt-in paths exclude A and report it; BigQuery
omits A, with query errors before omission in trials 1 and 3. All paths recover after re-enable. Maintenance
has individual observation ticks, with hollow diamonds at the first observation after disable and re-enable.
A shaded band marks 0 to 4 minutes in each trial.} \end{figure*}

\subsection{Key-state changes in the cloud} \label{sec:cloud} How does a provider key-state change affect
each path and other tenants? In an integrated run, every tested path stopped serving the affected tenant
and served it again after re-enable, and every DLQ message held input from that tenant. With 20 tenants,
the registered offer-time DLQ rule failed in all four trials because in-flight input committed after restoration.
No affected-tenant commit was observed from 120\,s after each request until restoration. The other 19
tenants' median ratios to a control stayed within about 3\% of one over whole intervals, except trial
1's message counts. In one destruction run, the report on the tenant's keys turned \texttt{COMPLETE} only
after Cloud KMS destroyed the key version.

\textbf{Key-state changes across the paths.} An integrated run observed a disable of A's key on each configured
key-aware path (Table~\ref{tab:paths}). A one-worker Dataflow job wrote A's, B's, and C's input into a
shared table, with a software CMEK key per tenant, the default write policy (\S\ref{sec:writes}), and
a DLQ. Maintenance refreshed the projection every 5\,min. Plans and reads were polled through the core
read API in strict and opt-in mode (\S\ref{sec:coverage}). Uncached BigQuery queries were scheduled every
20\,s. In three trials, A's only key version was disabled and re-enabled 1{,}500--1{,}800\,s later (Figure~\ref{fig:n8}),
with expectations and tolerances fixed beforehand. An earlier complete run lacked a validated clock bound
and was excluded.

\textbf{Writers and accounting.} All 326{,}882 acknowledged messages were accounted for: 276{,}302 committed
and 50{,}580 sent to the DLQ, none pending, missing, both, or duplicated, and no payload was altered.
B and C each committed 109{,}141 rows without duplicates. Every DLQ message was A's, \texttt{KEY\_REVOKED},
with its original bytes. After re-enable requests, producers sent 498 inputs that later went to the DLQ.
None was replayed.

\textbf{\system{} plans and reads.} Strict plans over A, and over A and B, were refused with \texttt{KEY\_UNUSABLE}
in every trial (those over A served again within 2.7\,s of re-enable). Opt-in plans excluded A's files,
and plans over B succeeded. During the disables, all 255 opt-in reads returned 600 test rows each for
B and C (coverage incomplete), and strict reads were refused.

\textbf{BigQuery through the projection.} Maintenance observed the disable after 201, 15, and 141\,s.
Once \system{} refreshed its projection, BigQuery answers excluded A 52--237\,s after the disable: queries
over A returned nothing, and whole-table queries matched B's and C's test cohorts alone. Before the exclusion,
two trials saw 27 internal errors naming no key, 13 on whole-table queries, which failed for all tenants.
Queries over B returned B's rows.

\textbf{B and C, and recovery.} Every eligible marker row, a tracked row of B or C, appeared on each required
path within 620\,s of its publish acknowledgement (810 checks); median delays met baseline tolerances
where measured (five were unmeasured in trial 3). Within 426\,s of each re-enable, A had new commits,
plans, reads, and queries. This is one low-rate run, so its times are observations, not bounds.

\phantomsection\label{sec:m3}\textbf{Worker-side envelope encryption.} After the writer lost its Cloud
KMS grant (\texttt{gcp-kms 403}), each refused batch's fourth recorded failure sent its original input
to the DLQ (\S\ref{sec:writes}). In HYOK mode the Vault belongs to the customer; for these qualification
runs, a separate test Vault played that role, and Dataflow wrote and read back six rows under two tenant
keys held in it. A Vault-wide policy cut refused all worker calls (one tenant's key); they resumed after
the restore, and a later authentication cut refused them.

\newcommand{\analyticsfigure}{\begin{figure*}[t] \centering\includegraphics[width=\textwidth]{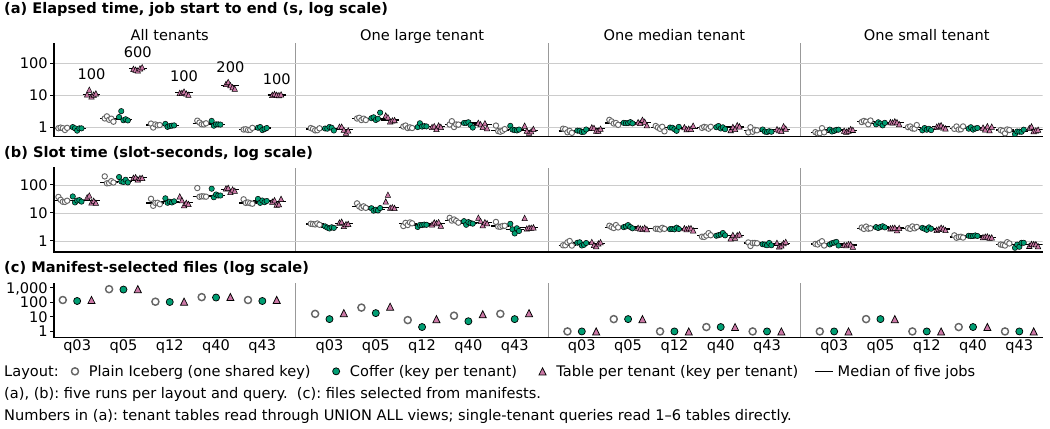}
\caption{The 300 plotted jobs of the three-layout comparison of \S\ref{sec:layouts} (table-per-tenant
jobs from a separate run). (a) Elapsed and (b) slot time per job; (c) file selections summed over fact-table
references, not file opens. q03--q43 are templates derived from TPC-DS (q05 reads all six fact tables);
tenants: large 12.6\,M rows, median 0.16\,M, small 0.08\,M, of 55.4\,M in our SF10 split.} \label{fig:analytics}
\Description{Three stacked dot plots share twenty queries: q03, q05, q12, q40 and q43 in each of four
scope groups, all tenants, one large tenant, one median tenant and one small tenant. Each row has one
logarithmic scale across all scopes. Layouts are plain Iceberg with one shared key, Coffer with a key
per tenant, and a table per tenant. Panels (a) and (b) show the 300 plotted jobs, five markers per layout
and query in run order, with black median ticks. Panel (a) shows elapsed seconds from job start to end,
excluding queue wait. The 25 all-tenant table-per-tenant jobs take 9.1 to 74 seconds; numbers above their
clusters give 100, 600, 100, 200 and 100 referenced tenant tables. The other 275 jobs take 0.6 to 3.1
seconds. Panel (b) shows slot-seconds: Coffer's median is 0.75 to 1.20 times plain Iceberg's. Panel (c)
shows file selections summed over fact-table references: Coffer and plain Iceberg select 104 to 741 and
109 to 785 files over all tenants, and only the tenant's files over one tenant (1 to 18 and 1 to 43);
the table per tenant selects 110 to 793 and 1 to 50. Single-tenant table-per-tenant queries read 1 to
6 tenant tables directly, bypassing the views.} \end{figure*}} \textbf{Twenty tenants, with a control.}
The workload wrote 20 tenants' input (1\,MiB/s, Zipf-skewed) through two Dataflow workers into one table,
with a CMEK key per tenant and a DLQ. An event phase tested three disables of one tenant's key version
and one removal of the Cloud Storage agent's grant on that key (20\,min each, 75\,min apart), and a control
phase then repeated the schedule without key-state changes on the same resources and settings. All twelve
validity gates passed. No workload message of 20{,}275{,}200 was duplicated or dropped, all 428{,}444
DLQ messages were the affected tenant's, and read polls used 400 further rows, all committed.

For the 19 unaffected tenants, we take the median of each tenant's ratio of the event phase to the control.
Over whole event and recovery intervals, the medians for visible messages and visibility latency were
within about 3\% of one in trials 2--4 (individual tenants: 0.959--1.024). Trial~1's message medians were
1.079 during the disable (individual tenants: 1.069--1.086) and 0.892 during recovery (0.888--0.909);
in the registered 600\,s windows they were 1.142 and 0.829, where trial~2's recovery median for p50 latency
was 0.958, consistent post hoc with publication timing at interval boundaries. One sequential pair cannot
show that the key-state changes had no effect.

Core reads excluded or refused the tenant within 24\,s of each disable, and queries through \system{}'s
refreshed projection excluded it after 81--121\,s. After the grant removal, with the version still enabled,
strict reads were refused as incomplete from 88\,s and BigQuery queries failed with \texttt{access\_denied}
from 121\,s (lags sampled every 20\,s, not bounds).

The registered outcome rule expected the affected tenant's messages offered from 120\,s after each request
until the restore to go to the DLQ. It failed in all four trials: of about 103{,}400 such messages per
trial, 775--971 per disable and 18{,}244 for the grant removal were still in flight (buffered or within
their retries) and committed only after the restore, as \S\ref{sec:writes} allows. No affected-tenant
commit was observed inside that window.

\analyticsfigure In two other runs of the event phase, invalid as wholes, one strict read failed with
a transport error instead of \texttt{KEY\_UNUSABLE}, and three onset checks failed by rule (reads begun
under 1\,s before a restore returned the tenant's rows). In one, the projection fell behind a fast-growing
day while its BigQuery binding still reported it current, so operators should monitor the projection's
own status and freshness (\S\ref{sec:external}).

\textbf{A destroyed key.} One cloud run put tenant A of a CMEK table on a key scheduled for destruction
at the 24\,h minimum, and B on a kept key. A's report on its keys (\S\ref{sec:shred}) was \texttt{INCOMPLETE},
with the version's state as its only reason, while its one key version was enabled or scheduled for destruction,
and \texttt{COMPLETE} with \texttt{PROVEN} permanence once Cloud KMS reported it destroyed. B's stayed
\texttt{INCOMPLETE}. After the scheduling and the destruction, plans over A and B were refused or excluded
A's 4 files, plans over B succeeded, and a provider read of A's object was refused. A write after the
destruction sent A's 6 rows to the DLQ with their originals and committed B's 6. Other retained copies
(DLQ messages, staging data, runner state, query results) were not inventoried, and several lie outside
both the report and the tenant's key, so the experimental claims cover only what the report lists.

\subsection{Layouts and analytical queries} \label{sec:layouts} How does a shared \system{} table compare
with other layouts? In BigQuery, over all tenants, it was about as fast as plain Iceberg and far faster
than a table per tenant, and used 1.01--1.17 times plain Iceberg's median slot time (geometric mean 1.09).
In one matched pair of \system{} deployments, the geometric mean of per-query ratios of median elapsed
times, per-tenant over shared key, was 1.017.

\textbf{Analytical queries on BigQuery.} One experiment split the six sales and returns tables of a dataset
derived from TPC-DS\footnote{This workload is derived from the TPC-DS Benchmark and is not comparable
to published TPC-DS Benchmark results, as this implementation does not comply with all requirements of
the TPC-DS Benchmark.}, at scale factor 10 (55.4\,M rows, 19.1\,GB of logical data) by customer among
99 Zipf-ranked tenants (exponent 1.1) and a catch-all; single-tenant queries used ranks 1, 50, and 99
(12.6\,M rows, or 22.7\%; 0.16\,M; 0.08\,M). It compared three layouts. The layouts were \system{} with
a CMEK key per tenant, queried in BigQuery through the key-aware projection, plain Iceberg (a shared Iceberg
table) under one Cloud Storage CMEK key, and a table per tenant and fact table (600 tables, a key per
tenant, \texttt{UNION ALL} views across tenants). Five query templates derived from TPC-DS ran over all
tenants and each of the three, five times per layout, interleaved within each run and uncached: q03 (November
store revenue by brand for one manufacturer), q05 (15 days of sales, returns, and profit by channel, over
all six tables), q12 (web revenue per item and its share of class revenue), q40 (net catalog sales before
and after a date), and q43 (sales per store by day of week). All 300 results matched a DuckDB oracle computed
from the query templates on the source data (Figure~\ref{fig:analytics}). \system{}'s median elapsed time
was 0.83--1.19 times plain Iceberg's (geometric mean 1.00), with equal bytes billed in every query. Its
median slot time was 1.01--1.17 times plain Iceberg's over all tenants and 0.75--1.20 times over one tenant.
For the large tenant, whose data was in 16 files in \system{} and 37 in plain Iceberg (their ingestion
paths differ), it was 0.75--0.87 times. Both shared layouts were partitioned by the tenant column, and
for single-tenant queries a metadata-planning check selected only that tenant's files (Section~\ref{sec:impl});
pruning by other filters was not tested. With different writers, this compares deployable layouts, not
per-tenant key cost alone. In a separate run, over all tenants, the table per tenant's median elapsed
time was 9.0--33 times the shared Iceberg table's, with each query referencing 100--600 tenant tables
through the views; \system{} was about as fast as the shared Iceberg table, so it too was much faster
than a table per tenant.

\textbf{A key per tenant against a shared key.} We ran the same queries on two \system{} deployments,
one per key arrangement, with equal file counts per fact table. Neither projection partitioned by the
raw tenant column. All 200 jobs passed the oracle, and the geometric means of the per-query median ratios
(per-tenant over shared) were 1.017 for elapsed time (range 0.866--1.202) and 1.048 for slot time. This
is a descriptive screening result for one deployment pair, not an equivalence test. Two attempts ended
before a counted query matrix. The third completed with unmatched arms, so we amended both loads to use
one spill shard per partition in the reported fourth attempt.

\textbf{Analytical queries on Trino.} We ran the BigQuery workload over the same data on a three-node
Trino cluster on Google Cloud. Trino queried \system{}'s files through the published Iceberg projection,
and byte-identical copies of them in a shared Iceberg table under one key and in a table per tenant under
each tenant's key. Every measured result matched the DuckDB oracle. Over all tenants, \system{} was slower:
its median elapsed time was 1.29--1.71 times the shared Iceberg table's. For the median and small tenants,
as in BigQuery, the two shared layouts performed similarly (0.94--1.44 times). \system{}'s median CPU
time was 0.96--1.13 times the shared Iceberg table's over all tenants and 0.93--1.13 times for the median
and small tenants. The exception was the large tenant: \system{}'s median elapsed time was 1.62--3.16
times the shared Iceberg table's, and its median CPU time 0.72--0.89 times. Most of the large tenant's
files are larger and hold several Parquet row groups. \system{}'s projection does not yet publish row-group
split offsets, so Trino scheduled one split per file through \system{}'s projection and one per row group
through the shared Iceberg table. As evidence, the table per tenant, which holds the same files under
the same tenant keys but records the offsets, was about as fast as the shared Iceberg table for the large
tenant (0.91--1.11 times its median elapsed time). We believe the missing offsets also slowed \system{}'s
all-tenant queries. Publishing the offsets is a future optimization. Over all tenants, the table per tenant's
median elapsed time was 2.6--4.4 times the shared Iceberg table's and 1.8--3.4 times \system{}'s, with
each query referencing 100--600 tenant tables; \system{} was thus faster than a table per tenant. Appendix~\ref{app:methods}
describes the setup of these experiments.

\subsection{Scale: table growth, plans, and reads} \label{sec:limitseval} How do publication, planning,
and reads behave as files and keys grow? In one cloud run, each 5{,}000-file step took about 2\,min as
a table under 100 tenant keys grew to 500{,}000 files. Dataflow reads returned the expected row IDs or
failed. Keyed read stages took longer.

\begin{figure}[t] \centering\includegraphics[width=\columnwidth]{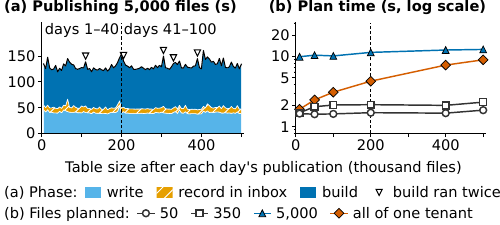} \caption{Cloud
growth of one canonical table under 100 tenant keys (one run). Each simulated day added and published
5{,}000 files in one step; 100 days made 500{,}000 files. (a) Time of each step, stacked by phase. (b)
Median time to plan a read over 50, 350 (100 at the day-2 checkpoint), or 5{,}000 files, the last under
all 100 keys, or over all files of one tenant. In (a), hollow downward triangles mark the five days when
the build ran twice after a server error. Dashed line: day 40, where the run was planned to stop.} \label{fig:growth}
\Description{Two panels share a horizontal axis, the table size after each day's publication, from 0 to
500 thousand files: each simulated day publishes one batch of 5,000 files, and 100 daily batches make
500,000 files. Panel (a), titled publishing 5,000 files, is a stacked area of the seconds needed to publish
a day's batch, one step per simulated day: writing the files takes about 40 seconds, recording them in
the inbox about 9 seconds and building the manifests about 80 seconds, so the top edge stays between 120
and 161 seconds across all 100 days. Five hollow triangles mark days whose build ran twice. A dashed vertical
line at 200 thousand files separates days 1 to 40, after which the run was planned to stop, from days
41 to 100. Panel (b), on a logarithmic axis, shows the median time to plan a read at six checkpoints.
A plan over 50 files stays near 1.5 to 1.7 seconds and one over 350 files near 2 seconds. A plan over
5,000 files under 100 keys rises slightly from 9.9 to 12.6 seconds. A plan over all files of one tenant
rises from 1.8 to 8.9 seconds. A legend under the panels names the three phases of panel (a) and the triangle,
and a second legend names the four selections of panel (b).} \end{figure} \textbf{Table growth.} One cloud
run grew a table of 100 tenants, each under its own CMEK key, by 5{,}000 one-row files a simulated day,
to 500{,}000 files after 100 days (Figure~\ref{fig:growth}). One writer wrote and recorded each day's
files and one builder published them, with single-attempt storage clients. The whole step took 120--161\,s,
with medians of 126, 127, and 131\,s over days 1--10, 11--50, and 51--100. Median plan times of three
fixed selections stayed flat or rose slightly (1.5--12.6\,s across them), and those of one tenant's growing
history rose from 1.8 to 8.9\,s. On five days an inbox delete met a server error and the build ran a second
time, ending with no pending entry. The run was planned to stop at day 40; its unplanned extension to
day 100 followed good early results, so we make no general scaling claim. The publication records account
for all 500{,}000 table files, but we did not finish counting the bucket's objects, so objects written
but never published (orphans) were not checked.

\textbf{Reads on Dataflow.} On four \texttt{n2-standard-4} workers, the public Beam read's median read
stage was 18.0\,s at 1{,}000 one-row files of a keyless table and 67.2\,s at 10{,}000. At 100{,}000 files,
two of three jobs returned the expected row IDs, in 787.5 and 522.6\,s. The third failed when 2 of its
file reads met transient storage errors, so no file was silently dropped, but the planned scaling comparison
could not be evaluated. Planning 100{,}000 files took 690--733\,s. Larger reads are open.

\textbf{Keyed reads.} Each arm read the same 10{,}000 rows in one-row files (100 tenants) on matched workers,
in three interleaved rounds, and all nine jobs read exactly. Per-tenant keys took 1.287, 1.111, and 1.129
times a shared key's read-stage time (medians: 90.3 against 78.3\,s, and 62.0\,s with no customer key),
so round 1 exceeded the pre-specified 15\% tolerance. Read workers issued the same two Cloud Storage requests
per file in every arm and no key call (planning made 100, 1, and 0 key probes), so the difference is consistent
with key work inside Cloud Storage, which we cannot observe.

\phantomsection\label{sec:c1}\textbf{Limits and compaction on the test machine.} The probe limits of \S\ref{sec:coverage}
bind: with 8 concurrent strict plans and delayed key answers, 1{,}588 of 4{,}462 (36\%) unrelated one-version
strict plans were refused over a healthy key. Compaction, in the experimental stateless maintenance mode
(published files only; limits in \S\ref{sec:compaction}), replaced 2{,}000 files with 20 in tables of
20 tenants, and in all 35 runs every row read back equaled the row written. In five 2{,}000-file tables,
between warmed versions of each table before and after compaction (not the counterfactual of never compacting),
planning was 18--24 times faster for all tenants and 3--3.6 times faster for one. The stateless build
stalls at about 4{,}000 files (a known defect), tables were built in smaller batches than planned, and
there were no engine reads, cloud storage, or key-state checks.

\subsection{Cost of per-tenant keys at ingestion} \label{sec:e1} What does a key per tenant cost at ingestion?
In \system{}'s ingestion runs with per-tenant keys, usage counters implied four to six key operations
per file. At 20\,KB median stored objects, the modeled paced-hour cost was 48--54\% above keyless ingestion.
At 1.32\,MiB, key fees were 6.4\% of the per-tenant arm's full-job cost under resource-based Streaming
Engine pricing.

\newcommand{\keycostfigure}{\begin{figure}[t] \centering\includegraphics[width=\columnwidth]{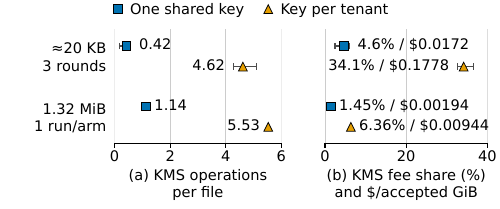}
\caption{Two ingestion workloads give no cost curve over file size. (a) Counter-derived key operations
per file. (b) Key fees at assumed list price divided by each arm's computed cost excluding key-version
fees (paced hour without publication at 20\,KB, full job at 1.32\,MiB). Labels give modeled key fees in
\$/accepted GiB. Markers show three-round means or single runs, whiskers the min--max across rounds.}
\label{fig:keycost} \Description{Two panels share two rows, one per experiment: about 20 kilobyte stored
objects in three rounds, and 1.32 mebibyte stored objects in one run per arm. Each row has a square for
one shared key and a triangle for a key per tenant. A marker is the mean of the three rounds or the single
run, and a whisker spans the smallest and the largest round. Panel (a) shows Cloud KMS operations per
file on an axis from 0 to 6: 0.42 with a shared key and 4.62 with a key per tenant at 20 kilobytes, and
1.14 and 5.53 at 1.32 mebibytes. Panel (b) plots key fees as a percentage of each arm's own computed cost
on an axis from 0 to 40. Labels also give modeled dollars per accepted GiB. At 20 kilobytes the shared-key
and per-tenant values are 4.6\% (\$0.0172) and 34.1\% (\$0.1778), respectively. At 1.32 mebibytes they
are 1.45\% (\$0.00194) and 6.36\% (\$0.00944). A legend above the panels names the two key configurations.}
\end{figure}} Three experiments compare per-tenant, shared, and no customer keys (Figure~\ref{fig:keycost}
shows two). Writers make the same storage requests per file and no key calls; Cloud Storage makes the
key operations.

\keycostfigure\textbf{Small files.} In each of three rounds, a one-hour Dataflow job per arm, on one \texttt{e2-standard-4}
worker, wrote 100 tenants' input (1\,MiB/s, 300\,s buffering) and committed all 3{,}686{,}400 rows, in
about 45{,}000 files (median object 20\,KB). One shared-key job wrote 65{,}820 files after a Streaming
Engine commit failure and was repeated (both reported). From the key project's \texttt{software\_usage}
quota counter (100 tokens per operation; Cloud Storage CMEK operations count against this quota since
February 2026~\cite{kmsQuotas}), regressing operations per minute on commits per minute gave 4.3--5.1
operations per file with per-tenant keys and 0.2--0.6 with the shared key. At the assumed \$3 per million
operations, per-tenant keys cost \$13--15 per million files versus \$10 for storage writes. Per accepted
GiB, per-tenant jobs wrote about 12{,}800 files at 20\,KB versus 569 at 1.32\,MiB, averaging \$0.18 versus
\$0.0094 in modeled key fees. The higher file count helps explain the higher 20\,KB fee shares, though
workloads and cost bases differ. Per-tenant fees accounted for 32.6--36.5\% and shared-key fees 2.5--6.0\%
(mean 4.6\%, or 4.4\% with range 1.9--6.0\% if round 3's counter was the repeat's). Excluding publication,
the modeled per-tenant/keyless paced-hour cost ratio was 1.48--1.54 here and 1.11--1.12 with ten tenants
at about 780\,KiB of input per file (estimated 4.1--4.5 operations per file). We excluded that experiment's
second operating point after it failed its validity gates.

\textbf{Large files.} In the third experiment, each arm ran one job on a 32\,GB worker (100 tenants, 4\,MiB/s,
1{,}800\,s flush window), writing 8{,}000 files of median stored size 1.32\,MiB. Two earlier no-key attempts
on 16\,GB failed under write-buffer memory pressure at the final flush. Shared and per-tenant keys drew
1.14 and 5.53 operations per file. Key fees were 1.45\% and 6.36\% of the respective arms' computed full-job
costs, excluding key-version fees (\$0.06 per version-month). Under resource-based Streaming Engine pricing,
the per-tenant share exceeded our predicted 3--6\% but stayed below the separately declared 10\% ceiling.
Under data-processed pricing it was 3.2\%. Counters lack key labels, so attribution assumes the declared
exclusive use of the project's Cloud KMS. One fixed-order run per arm cannot establish cost differences
between arms.

\textbf{Attribution.} An audit-logged replay (three tenant keys, one worker, 479 files of about 20\,KB)
reproduced 4.95 Cloud KMS operations per file, nearly all Decrypt. The writer made exactly three requests
per file without retries. In isolation, upload initiation, finalization, and a metadata read drew about
2, 4, and 1 Decrypts, respectively, versus 7.4 per object with all three back to back. Cloud Storage's
documented batching of identical key requests~\cite{gcsEncBlog} may explain the lower replay and shared-key
counts. CMEK also encrypts each object's checksums~\cite{gcsCmek}. In these runs, key fees thus followed
files, not bytes: a high share of a small absolute cost, which fewer, larger files at ingestion could
reduce; compaction helps only later reads (\S\ref{sec:c1}). \ignorespaces

\section{Conclusion} \label{sec:conclusion} To our knowledge, \system{} is the first lakehouse that gives
each tenant independent key control over its files in a shared table, with defined responses when that
key becomes unusable. Its central idea is the key dependency model. Each file holds one tenant's data
under that tenant's key. With keys in Cloud KMS or Vault, each file commit records the tenant and exact
key version, which identify the files a key-state change affects. \system{} observes keys without managing
them, builds on Apache Beam, and publishes a projection for external SQL engines. In the integrated cloud
run, every tested path stopped serving a tenant after we disabled its only key version and served it again
after re-enable. Other tenants' writes were committed and opt-in reads returned their rows. Across single-tenant
and all-tenant queries through BigQuery, \system{}'s median elapsed time was 0.83--1.19 times shared-key
Iceberg's, and its median slot time was 0.75--1.20 times Iceberg's. Trino returned the expected result
in every measured query execution.

\begin{acks}
We thank Hongliang Liu, Yuhao Wu, Ran Xia, Jay Sampet, and Xin Wang for their reviews of
this paper.
\end{acks}
\bibliographystyle{ACM-Reference-Format} 

 \appendix\section{Experimental Methodology} \label{app:methods} This appendix consolidates the experimental methodology
described in the paper, covering workloads, compared configurations, procedures, measurements, and correctness
checks. Unless stated, these runs used Cloud KMS software keys in CMEK mode. All data in these experiments
were synthetic, and all keys were created for experiment use only; no customer data or customer keys were
used.

\subsection{Analytical queries through BigQuery} We split the six sales and returns fact tables of a TPC-DS-derived
dataset (scale factor 10) by customer among 100 tenants: 99 Zipf-ranked tenants (exponent 1.1) and a catch-all.
Three layouts held this data. In \system{}'s layout, each fact table was one shared table with a key per
tenant, which BigQuery queried through \system{}'s Iceberg projection. In the second layout, plain Iceberg,
each fact table was one shared Iceberg table, all under one key. Both shared layouts were partitioned
by the tenant column. The third layout had an Iceberg table per tenant and fact table, 600 in all, with
a key per tenant. Queries over all tenants read these tables through \texttt{UNION ALL} views, and single-tenant
queries read 1--6 of the tenant's own tables directly.

Five query templates derived from TPC-DS (q03, q05, q12, q40, and q43) ran in four scopes: all tenants,
and one large, one median, and one small tenant (ranks 1, 50, and 99). In each run, we interleaved five
uncached repeats per template, scope, and layout and checked each answer against DuckDB on the source
data. We compared median elapsed time, median slot time, and bytes billed. We counted files selected from
manifests, summing over fact-table references rather than file opens (Figure~\ref{fig:analytics}), and
for single-tenant queries on both shared layouts checked that metadata planning selected only that tenant's
files. For the comparison of the two shared layouts, we loaded \system{} with one spill shard per partition.
Plain Iceberg was loaded with the Iceberg Python library and committed in one append per table; because
the two ingestion paths differ, its files differ in number and size from \system{}'s (676 against 637
for the six fact tables; 37 against 16 for the large tenant). We compared the table-per-tenant layout
with plain Iceberg on the same data and queries in a separate run, using that run's plain Iceberg timings.
In that run, plain Iceberg was committed with one append per tenant (100 manifests per table) and its
all-tenant queries used 1.5--1.9 times the single-append run's median slot time, so we omit the slot-time
ratio for that comparison.

In the paired comparison, two \system{} deployments ran the same queries with matched file counts per
fact table. Neither projection partitioned by the raw tenant column. For elapsed and slot times separately,
we took the geometric mean of the per-query ratios of per-tenant-key to shared-key medians (Section~\ref{sec:layouts}).

\subsection{Queries through Trino} We ran Trino~484 on Compute Engine with an \texttt{n2-standard-4} coordinator,
two \texttt{n2-highmem-8} workers, and an \texttt{e2-standard-4} client; Trino's Iceberg connector~\cite{trinoIceberg484}
used a PostgreSQL-backed JDBC catalog and read the table files from Cloud Storage. \system{} used the
same data and tenant assignment as in BigQuery to write the six fact tables to 618 files of at most one
million rows (740 Parquet row groups; 56 files held more than one). The shared Iceberg table and the tables
per tenant held byte-identical copies of these files, registered in one append per table with the Iceberg
Python library, which records row-group offsets. The layouts thus differed only in metadata and keys:
each tenant's CMEK key for \system{} and the tables per tenant, one shared key for the shared table. We
checked every file's key in Cloud Storage's object metadata. We registered \system{}'s Iceberg projection
in the catalog once and used it throughout without a refresh. Trino's split settings stayed at their defaults,
with its Iceberg metadata cache and an in-memory file-system cache (about 1\,GiB per worker, files of
at most 8\,MiB) enabled. After one unmeasured warm-up execution per query and layout, each of the 20 queries
ran five times per layout, interleaved (100 measured executions per layout). We compared medians of elapsed
time excluding queueing and of Trino's total CPU time over all tasks, and counted each execution's fact-table
scan splits (Section~\ref{sec:layouts}). For the large tenant, a query had 2--18 such splits through \system{}'s
projection and 10--74 through the shared Iceberg table and through the tables per tenant.

\subsection{Key events and keyed reads} A Dataflow job wrote input from tenants A, B, and C. In three
trials we disabled and re-enabled A's only key version. We tracked A's writes from first refusal to next
commit and polled strict and opt-in core plans and reads (Figure~\ref{fig:n8}). Maintenance refreshed
the projection every 5\,min. We scheduled uncached BigQuery queries every 20\,s. From the disable request,
we measured the time to the first empty A-only answer and to the first whole-table answer matching B's
and C's test cohorts alone (Section~\ref{sec:cloud}).

For keyed reads, matched workers read the same 10{,}000 rows in one-row files with no customer key, one
shared key, and one key per tenant. We checked the returned row IDs and compared per-tenant and shared-key
read-stage times within each of three interleaved rounds (Section~\ref{sec:limitseval}).

\subsection{Ingestion and key operations per file} Dataflow jobs compared the same three key arrangements
for 100 tenants: three small-file rounds (1\,MiB/s, 300\,s buffering) and one large-file run per arm (4\,MiB/s,
1{,}800\,s flush window). From the key project's quota counter (100 tokens per operation), we regressed
per-minute operations on commits for small files and used counter-derived operations per file under the
declared exclusive use of its Cloud KMS for large files. At an assumed \$3 per million operations, we
took key fees as a share of cost excluding key-version fees (paced hour without publication for small
files, full job for large files; Figure~\ref{fig:keycost}). An audit-logged replay measured key operations
per file, and we tested upload initiation, finalization, and metadata reads in isolation and back to back
(Section~\ref{sec:e1}).

\end{document}